\documentclass[twocolumn]{aastex701}

\submitjournal{ApJ}

\begin{document}

\title{Dynamics of Mass Transfer in Vela X-1}


\author[orcid=0000-0001-9691-6803,sname='Blondin']{John M. Blondin}
\affiliation{North Carolina State University, Department of Physics and Astronomy}
\email{john_blondin@ncsu.edu}

\author[orcid=0009-0003-5882-9663,sname='Taylor']{Anna Ruth Taylor}
\affiliation{University of Arizona, Lunar and Planetary Laboratory}
\email{annartaylor@arizona.edu}

\begin{abstract}
We use 3D hydrodynamical simulations of the circumstellar gas flow in the high mass x-ray binary Vela X-1 to investigate the gravitational capture of the supergiant's wind and subsequent accretion onto the neutron star companion.
We describe a new, unique computational model using two coupled spherical grid systems with one grid centered on each of the two 
stars in this interacting binary star system.
We present simulations with differing terminal wind speeds and supergiant radii for a total of 6 simulations. 
We find 3 distinct types of accretion. For a fast, relatively undistorted stellar wind, we find results 
consistent with typical Bondi-Hoyle-Lyttleton (BHL) accretion with the formation of a wind bowshock. 
Contrary to idealized BHL simulations, we find that the post shock flow is
highly turbulent with a gradual decrease in Mach number as the flow accretes to smaller radii. 
For a supergiant filling its Roche lobe, we observe the formation of a tidal stream feeding a large accretion disk around the
accreting neutron star, as expected for semi-detached binary stars.  
In the intermediate case, we find the formation of a wind bowshock, but the accreting wind has 
sufficient angular momentum to form an accretion disk.  This wind-captured disk scenario occurs when the stellar wind is 
sufficiently slow and the stellar radius is sufficiently smaller than the Roche lobe.  The disk may fit entirely within 
the BHL bowshock, or extend outward to force a bowshock around the disk itself.
\end{abstract}


\section{Introduction} \label{sec:intro}

Vela X-1 is a close binary system composed of a blue supergiant (HD 77581) in an 8.964-day orbit with a neutron star.  
It is a well-studied example of a class of binary systems known as high-mass X-ray binaries (HMXBs) in which 
a neutron star or a black hole is in a close orbit with an O or B star that possesses a strong stellar wind
driven by radiation pressure.  The transfer of mass from the OB star onto the compact companion powers the strong X-ray luminosity
of these systems. 
Vela X-1 is often referred to as the archetypal wind accretion system, wherein the mass accreted onto the neutron star is gravitationally
captured from the dense wind of the supergiant.

The concept of wind accretion was first discussed
by \citet{davidsonostriker} as an explanation of the X-ray flux from Cen X-3.
They also pointed out the relevance of wind accretion to Vela X-1.
They suggested that the dynamics of the circumstellar gas
could be locally approximated by gravitational accretion from a uniform upstream flow 
using the results of \citet{HL1939} for an idealized problem of a point mass traveling through a uniform medium.
To address global climate change, 
\citet{HL1939} suggested that as the Sun moves through an interstellar cloud it would gravitationally accrete interstellar gas,
and the subsequent release of the gravitational potential energy of that gas would increase the luminosity of the Sun.
They argued that as a gravitational source of mass $M$ moves through a uniform gas of density $\rho_\infty$ with a relative speed $v_{rel}$,
any upstream gas with an impact parameter less than the accretion radius defined by 
$R_{acc} = 2GM/v_{rel}^2$ will be accreted onto the gravitational source.
The mass accretion rate is then given by the mass flux through an area of $\pi R_{acc}^2$:
\begin{equation}
    \dot M_{HL} = \pi R_{acc}^2\rho_\infty v_{rel} = 4\pi \frac{(GM)^2 \rho_\infty}{v_{rel}^3}.
    \label{eqn:HL}
\end{equation}
Subsequent analysis of this idealized problem using fluid dynamics rather than ballistic trajectories derived the same result 
but suggested a smaller coefficient of $2.5\pi$ \citep{BH1944}.  All of these previous works assumed the formation of a tailshock and subsequent accretion through a column on the down-wind side of the accreting star, whereas the true flow for supersonic values of $v_{rel}$ forms a bowshock in front of the accreting star. A review of this idealized Bondi-Hoyle-Lyttleton (BHL) problem is given by \citet{Edgar2004}.

Computational fluid dynamics has been used to study this BHL problem for more than 50 years.  Using 2D axisymmetric simulations of relatively 
low Mach number flows, \citet{Hunt1971} suggested a coefficient of $\sim 3.5\pi$ for Equation \ref{eqn:HL}.  
More recent simulations in 2D and 3D
find a coefficient of $\sim 2.7 \pi$ \citep{blondinraymer,xustone}, with slightly smaller values for simulations that follow the flow to smaller radii.

By the time x-ray binaries were discovered, it was understood that mass transfer in close binaries
could also occur through tidal forces pulling gas off one star and on to the other.  
If one treats the gravity of the two stars as point sources, the surface of a co-rotating star will coincide with a surface of constant effective potential defined as
\begin{equation}
    \Phi = -\frac{GM_{sg}}{r_{sg}} -\frac{GM_{ns}}{r_{ns}} - \frac{1}{2}\Omega_{orb}^2 r_{cm}^2.
    \label{eqn:Roche}
\end{equation}
Here $M_{sg}$ and $r_{sg}$ ($M_{ns}$ and $r_{ns}$) are the mass and distance to the supergiant (neutron star), $\Omega_{orb}$ is the 
rotational frequency of the binary system, and $r_{cm}$ is the distance to the rotation axis of the binary system.
There exists a critical value of this potential defined by the maximum volume of a closed surface at that potential.
This critical potential, $\Phi_{Rl}$, describes the Roche lobe around each star and the point in between the two stars where the two Roche lobes meet is the inner Lagrange point, $L_1$.  In a semi-detached binary system one star fills its Roche lobe such that matter on its surface is able to freely flow across the $L_1$ point and fall towards the other star in a process referred to as Roche lobe overflow (RLO).
\citet{davidsonostriker} noted that RLO is another mass transfer process
relevant to x-ray binary systems with smaller stellar companions like Her X-1 that are close to filling their Roche lobe.  

In the case of high-mass donor stars as in Vela X-1, RLO would occur on the relatively short thermal timescale of the supergiant envelope because the orbit will shrink as the matter is transferred from the more massive star to the less massive neutron star \citep{2023.book}.  
The result would be an 
exponentially increasing mass accretion rate as the Roche lobe shrinks into the envelope of the supergiant.
One therefore expects that persistent HMXBs with a neutron star are powered by wind accretion rather than RLO,
although there could be a phase of 'beginning atmospheric RLO' producing sub-Eddington mass accretion rates \citep{Savonije1983}.

This bimodal mass transfer process for x-ray binaries was noted by both \citet{davidsonostriker} and \citet{shakurasunyaev}.
\citet{shakurasunyaev} went on to describe the structure and appearance of the accretion disk that would be expected to form in the case of RLO.  In practice, wind accretion and RLO are simply extremes on a continuum of possible mass transfer dynamics in HMXBs.  
Indeed, \cite{FriendCastor} pointed out that the evolution of HMXBs would be a continuous transition from wind accretion to RLO.
If the OB star is well within its Roche lobe, the stellar wind will be close to axisymmetric 
(with possible stellar rotation breaking spherical 
symmetry.  In addition, if the wind is sufficiently fast that $R_{acc}$ is much less than the binary separation $D$, then the BHL model of wind accretion is a good approximation.  On the other extreme, if the Roche lobe is at sufficiently high density in the OB star's photosphere, mass flux through the $L_1$ point can dominate the mass loss from the star and mass transfer is described by RLO.  
In between those models, tidal effects will lead
to an enhanced wind along the line of centers between the stars, resembling a tidal stream as the star becomes close to filling its Roche lobe \citep{FriendCastor,bsk1991,elmellah2019,Hirai2021}.  
\citet{windrlof} refer to this as 'wind RLO' 
and suggest it may play a role in ultra-luminous x-ray sources 
because this phase of mass transfer could potentially last longer than full RLO, yet the mass
accretion rate from such a tidally-enhanced wind could produce super-Eddington rates.  The result would be an HMXB-like system
with stable, very high mass accretion rates needed to explain ultra-luminous x-ray sources.

The challenge of applying BHL theory to specific HMXB systems is made difficult by the strong dependence 
of $\dot M_{HL}$ on the relative velocity of the stellar wind with respect to the accreting object.
Uncertainties in not just the terminal speed of the wind but also the rate of wind acceleration lead to 
large uncertainties in the mass accretion.  Moreover, if the limit of $R_{acc} \ll D$ is not satisfied, then
the wind is diverging, accelerating, and being deflected by the Coriolis force on the length scale of the accretion.
In this case, realistic estimates of the mass accretion rate demand 3D hydrodynamic simulations.
Some recent examples of numerical simulations of wind accretion in 3D include \cite{elmellah2019} and \cite{xustone}. 

In addition to 2D and 3D simulations of BHL, \cite{xustone} present two simulations that include the effects of
the rotating binary system. Their upstream boundary conditions are set by a simple spherical wind profile. Their model for Vela X-1
assumes a relatively fast wind such that $R_{acc}/D$ is relatively small and the flow closely resembles their BHL simulations. 
The mass accretion rate remains approximately constant and the angular momentum of accreted material is relatively small with some fluctuation.
However, they note that the bowshock is more stable in their Vela X-1 model compared to their BHL models, 
which they suggest is the result of the orbital dynamics.
They also present a model for OAO 1657-415 with a very slow wind speed of 250 km s$^{-1}$.  In this case $R_{acc} \sim D$ and the 
accretion flow is asymmetric and highly variable.  This simulation shows evidence for nearly Keplerian flow around the accretor, although this 'disk-like structure' is relatively thick and turbulent.  This is likely the result of their assumption of adiabatic flow.  If the gas was allowed to lose thermal energy, it might collapse into a familiar thin accretion disk \citep{shakurasunyaev}.  \cite{xustone} point out that not all the accreted mass moves through this disk-like structure; a significant fraction of the mass accretion occurs near the poles in their simulation of OAO 1657-415.

A similar approach was taken by \cite{elmellah2019} but with a more sophisticated model for the stellar wind from the surface of 
the (spherical) supergiant to the outer boundary of their hydrodynamic simulation.  Rather than assume a radial profile of the wind speed, they use the method described in \cite{Sander2017}
to self-consistently calculate the radial acceleration of the wind.
They consider two cases for Vela X-1: a heavy slow (HS) model where the accretor is heavy with $M_{ns} = 2.5 M_\odot$ and a slow wind, 
and a light fast (LF) model where the accretor has a mass of $M_{ns} = 1.5 M_\odot$ and the radiative acceleration is enhanced 
by 50\% to produce a faster wind. Their LF model, designed to have a small $R_{acc}$, produces a relatively axisymmetric wind bowshock and closely resembles BHL accretion.  Their HS model with a relatively large $R_{acc}$ produces a very asymmetric wind approaching the neutron star resulting in a
strongly asymmetric wind bowshock and the formation of a disk-like structure near the inner surface of the computational grid.

These results showing evidence of an accretion disk in the case of a slow stellar wind are consistent with an
analysis of the accretion of angular momentum from the companion stellar wind \citep{2019PASJ}.  In the context of asymptotic giant branch binary systems, \citet{HuarteEspinosa} also found wind-captured disks using 3D simulations.

While previous 3D hydrodynamical simulations assumed a spherical supergiant, 
the stellar wind from HD 77581 may be strongly aspherical due to rotational and tidal distortion of the star, focusing of the wind into the equatorial plane by the wind-compressed disk effect \citep{1993ApJ...409..429B,OCB1994}, 
and the dynamics of the rotating binary system.  
While it is generally argued that RLO is not occurring in Vela X-1, the radius of HD 77581 is relatively close to its Roche lobe.
The stellar radius is $\sim 30 R_\odot$ \citep{kretschmar2021}, while 
the Roche lobe radius is $\sim 31 R_\odot$, although the latter is dependent on the derived masses of the component stars.  
The rotational velocity of HD 77581 is of order 100 km s$^{-1}$ \citep{kretschmar2021}. This corresponds to a slightly smaller rotational rate than 
assuming co-rotation, but still a significant fraction of the critical rotation rate.  
Thus, a full 3D model of the stellar wind, from the surface of the distorted supergiant down to small radii from the
accreting neutron star, is needed to realistically compute the dynamics of the circumstellar gas and
the resulting mass transfer rate.

We present our unique binary star model using two coupled spherical grid systems in Section \ref{sec:method}, including the
radiative driving of a stellar wind and the inclusion of radiative cooling to allow the formation of a thin accretion disk.
We define six different models parameterized by the size of the supergiant and the speed of its wind.
In Section \ref{sec:wind} we describe the effects on the stellar wind due to rotational and tidal distortion of the 
supergiant as well as the dynamics of the binary system.  
In Section \ref{sec:accretion} we describe the resulting accretion dynamics of the 
six different models, differentiated into three distinct regimes:  BHL, RLO, and wind-captured disk accretion.
We summarize our conclusions and discuss the limitations of our models in Section \ref{sec:conclusion}.

\section{Numerical Model} \label{sec:method}

In this paper, we present high-resolution 3D simulations of the circumstellar gas dynamics in Vela X-1 using the binary system parameters shown in Table \ref{tab:params}. \citet{kretschmar2021} provides a comprehensive review of available data showing a range of 
estimates of the stellar masses in Vela X-1.  We chose a neutron star mass of $1.8\,M_\odot$ and a supergiant mass of
$23\,M_\odot$
as roughly mean values of published stellar masses over the past two decades.
Our approach is to extend the early 2D models
of \citet{bkf1990} to the full 3D domain of the binary system and couple that with a second spherical grid around the 
accreting neutron star in a manner similar to \citet{xustone} and \citet{elmellah2019}.  
Each of these spherical grid systems uses roughly one degree angular resolution (using $96\times 288\times 2$ zones for two overset grids each) and 384 radial zones with varying resolution as described below.

We use the VH-1 hydrodynamics code to evolve the Euler equations for an ideal, inviscid gas in a frame co-rotating with the binary system (see Appendix \ref{app:euler}).  We assume a circular orbit such that the positions of the two stars remain fixed with respect to the computational frame.  This is the
same code described in \cite{Blondin_2009} and is based on the Lagrange-Remap implementation of the Piecewise Parabolic Method described in \cite{colellawoodward}.  This scheme is third order in space and second order in time, making it well-suited for resolving shocks and contact discontinuities using modest grid sizes. We use an adiabatic index $\gamma = 5/3$, but impose a minimum temperature in the gas of 40 kK corresponding to the assumed effective temperature of the supergiant.  With the assumption of an average mass per particle of $1.21\times 10^{-24}$ gm, this temperature corresponds to a sound speed of 21 km s$^{-1}$.  
 We chose a value of $T_{eff}$ on the high end of the range ($33.7\pm 5.2$ kK) found by \citet{kretschmar2021} in order to reduce the computational cost of spatially resolving the atmosphere of the supergiant.  Using a lower $T_{eff}$ would decrease the scale height in the atmosphere and shrink the width and speed of the tidal stream in RLO.  The former could reduce the effects of tidal distortion on the wind geometry (Section \ref{sec:wind})  by reducing the height of the subsonic wind acceleration region relative to the spatial scale set by the effective potential, $\Phi/\nabla\Phi$.  The latter would produce a smaller mass flux through the $L_1$ point (Table \ref{tab:mf}).  The linear theory presented by \citet{LubowShu} finds that the mass flux scales as $T^{3/2}$.

\begin{deluxetable}{ccc}[!ht]
\label{tab:params}

\tablecaption{Vela X-1 Model Parameters}
\tablewidth{8pt}
\tablehead{
\colhead{Parameter} & 
\colhead{Symbol} & 
\colhead{Value}  
}
\startdata
Mass of neutron star & $M_{ns}$ & 1.8 $M_\odot$ \\
Mass of supergiant & $M_{sg}$ & 23.0 $M_\odot$ \\ 
Orbital Period & $P_{orb}$ & 8.964 days \\
Binary Separation & $D$ &  $3.69 \times 10^{12}$ cm \\
Temperature of supergiant & $T_{eff}$ & 40,000 K \\
\enddata  
\end{deluxetable}

Given that one needs to follow the accretion flow over orders of magnitude in distance from the neutron star, a spherical coordinate system is the natural choice for these studies.  Unfortunately, in 3D this choice creates severe problems with the Courant limit on the time step in explicit methods, as well as unacceptable artifacts associated with the coordinate singularity of the polar axis.  The yin-yang approach \citep{kageyamasato} solves these problems by using two spherical polar grids aligned by 90 degrees with respect to each other.  The polar regions of one grid are replaced by the equatorial region of the other, with overlapping regions used to implement boundary conditions.  The angular resolution is 96$\times$288 for each of the yin and yang grids that nominally span 0.5$\pi$ in polar angle $\theta$ by 1.5$\pi$ in azimuthal angle $\phi$.  In practice, the grids span slightly larger domains to allow for overlap with boundary zones from the opposite grid.  This provides roughly one-degree resolution.  This yin-yang grid has been used to compute the first resolved BHL accretion simulation in 3D \citep{blondinraymer}.

\subsection{Binary Grid\label{subsec:binarygrid}}

In order to accurately model the launching of a radiatively-driven wind from the photosphere of the supergiant as well as follow the accretion flow down to small distances from the neutron star, we employ two coupled spherical grid systems. Each spherical grid is itself composed of coupled partial spherical grids following the yin-yang method.  One spherical grid system  is centered on the donor star and the other is centered on the neutron star.  We refer to these as the supergiant grid and neutron star grid, respectively. 
The supergiant grid is tailored to provide high radial resolution in the transonic region of the stellar wind and in the vicinity of the inner Lagrange point.
The neutron star grid is designed to allow accurate evolution of the flow to very small distances from the accreting neutron star.  This approach is similar to that 
used by \citet{elmellah2019} except that they used a semi-analytic model for the supergiant wind and only evolved the fluid equations on a grid centered on the neutron star.

\begin{figure}[ht!]
\plotone{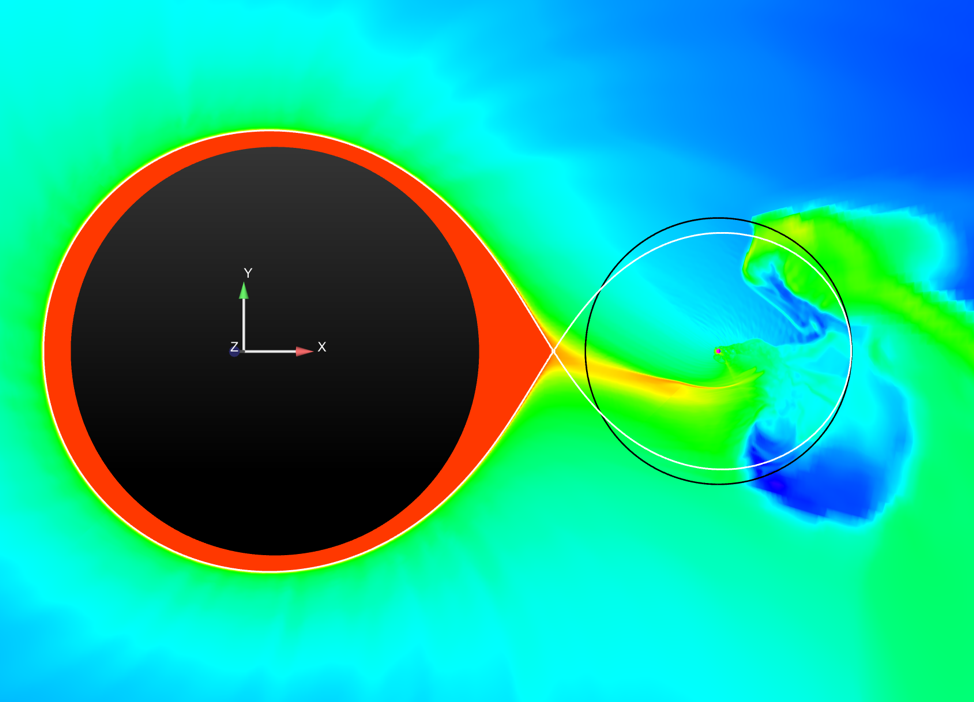}
\caption{The gas density in the equatorial plane (z=0) of the binary system, illustrating the system, grid, and Roche geometries.  The white line demarks the critical equipotential surface with the $L_1$ point at the crossing in the center of the figure.  The black line defines the outer radius of the neutron star computational grid.  The outer circumference of the black circle on the left defines the inner radius of the supergiant grid and the red region around it is the unused portion of that grid that falls below the surface of the supergiant (here the stellar surface is very close to the Roche lobe). 
\label{fig:grid}}
\end{figure}

The radial dimension uses 384 non-uniform zones, although not all of these zones are used in a given simulation.  Grid zones inside the surface of the supergiant are not updated in the hydrodynamic evolution and the inner boundary of the neutron star grid can be a zone index $> 1$ in models with an accretion disk to avoid extremely small time steps.  The radial grid for the neutron star uses a constant $\Delta r/r$, from the inner boundary to the outer boundary at 15\% of the binary separation. This outer radius is meant to roughly approximate the Roche lobe of the compact star, but is kept within the $L_1$ point as shown in Figure \ref{fig:grid}. 
The inner radius is chosen with computational cost in mind, since the Courant-limited timestep of the gravitational flow near the compact object scales as radius to the 3/2 power.  The inner radius is chosen small enough to capture the formation of an accretion disk, but not much smaller.  Moreover, the accretion dynamics at smaller radii are likely to be dominated by the compressed magnetic field of the neutron star which is not included in our models.  
For the supergiant grid, the radial grid spacing is tailored to the geometry of the star, as described in the next subsection.  The chosen grid spacing leads to roughly comparable zone sizes between the two grids along the leading edge of the neutron star grid facing the supergiant, but presents a significant mismatch on the trailing side.  As a result, small dense features flowing off the trailing edge of the neutron star grid are immediately under-resolved on the supergiant grid.  This lack of resolution is manifested in a discontinuous drop in density of such features at the grid boundary as they flow away from the binary system.

  The gas flow on the two star grids is coupled to allow dynamical flow between the two grids.
This is accomplished by using the updated (time evolved) data on the supergiant grid to set boundary conditions on the neutron star grid.
The neutron star grid is then updated (requiring many, smaller time steps) using these boundary conditions.
Finally, the updated gas variables on the 
higher-resolution neutron star grid are used to replace the values on the supergiant grid.  
If the radial boundary flow off the neutron star grid is supersonic, the boundary condition at that angle is replaced by outflow boundary conditions enforcing zero gradients. A linear interpolation between the nearest eight neighbors is used in all the grid-to-grid mapping for both the binary star grids and the yin-yang grids that comprise them.  The neutron star grid typically runs with a much smaller time step (in practice the ratio of time steps is in the range of 100 to 2000).  Thus, the sequence for each time step on the supergiant grid is (1) map data from the supergiant grid onto the boundary zones of the neutron star grid, (2) evolve the gas dynamics on the neutron star grid for N time steps using the Courant-limited time step, dt, calculated for that grid, (3) map the updated fluid variables from the neutron star grid to the appropriate domain of the supergiant grid, and (4) evolve the gas dynamics on the supergiant grid for a single time step of N$\cdot$dt.

\subsection{Supergiant Radius\label{subsec:models}}

\begin{figure}[!tbph]
  \centering
    \plotone{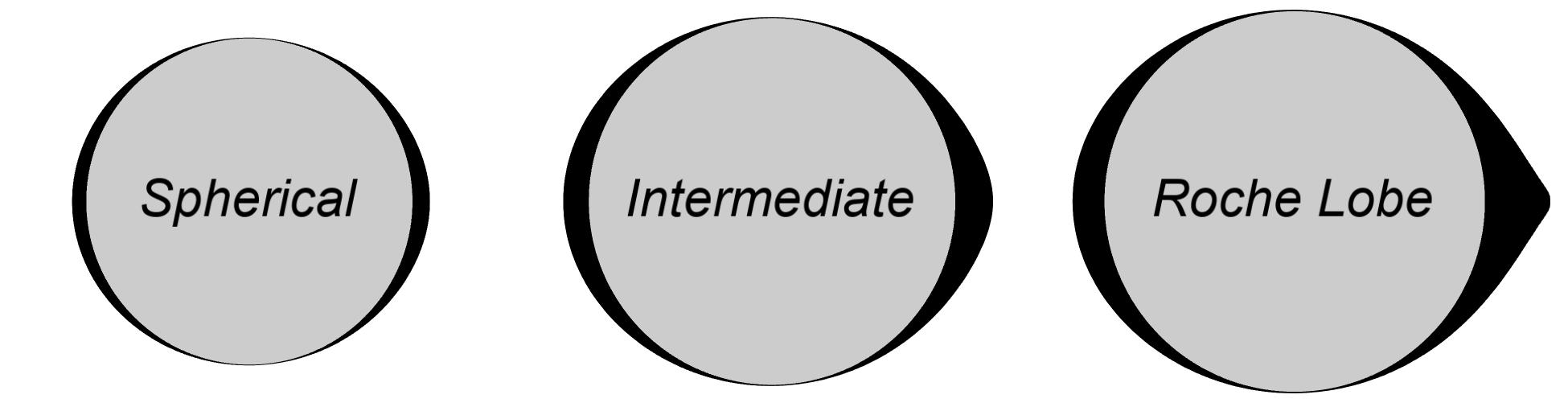}
    \caption{Visualization of the differing geometries of the supergiant donor, shown as a 2D slice in a plane perpendicular to the equator (y=0) in which the neutron star would be on the right side of each slice. The inner edge of the black ring is the spherical inner surface of the computational grid.  The outer edge is the surface of the star. 
    \label{fig:roche}}
\end{figure}

Observational constraints suggest the supergiant in Vela X-1 is relatively close to filling its Roche lobe, 
 with most measurements falling in the range of 28 $R_\odot$ to 32 $R_\odot$\citep{kretschmar2021}.  
For the binary parameters listed in Table \ref{tab:params} and used in this work, the volume-averaged radius of the Roche lobe is 31.7 $R_\odot$.
Given that the wind dynamics are very sensitive to how close the photosphere is to the Roche lobe, we chose to run models with three slightly different stellar radii as illustrated in Figure \ref{fig:roche}.  
One set of models uses a supergiant radius that matches the radius of the Roche lobe.  
Specifically, the \added{inner radial} boundary condition of a fixed photospheric density of $2\times 10^{-11}\,{\rm g\, cm^{-3}}$ is placed at the Roche surface (to the spatial accuracy of our computational grid\added{; in this case $\Delta R = 2.0\times 10^9$ cm}).  We refer to this geometry as 
the \textit{Roche lobe} model.  At the other extreme we chose a small (relative to the Roche lobe) supergiant radius of
26.1 $R_\odot$ to produce a model with a nearly spherical supergiant.  While this is significantly smaller than most observational estimates, 
it provides a model with a roughly spherical wind for comparison to previous wind accretion models.  We refer to this geometry as
the \textit{Spherical} model.  The third choice is a radius slightly smaller than the Roche lobe such that RLO is not relevant but there is 
significant tidal distortion that could alter the wind geometry.  For this \textit{Intermediate} case we used a radius of 30.2 $R_\odot$.
We use the Roche lobe calculator developed by \citet{https://prism.ucalgary.ca/handle/1880/50423} to relate the volume-averaged radius of the distorted star, $R_{sg}$ to the Roche lobe filling factor $Fill \equiv \Phi_{RL}/\Phi_{sg}$ \citep{1984ApJS...55..551M}. 
These values are shown in Table \ref{tab:names}. 

The radial spacing of the supergiant grid is adjusted to this stellar geometry to provide consistent resolution at the photosphere.   
For the \textit{Spherical} model with significant rotational distortion but minimal tidal distortion, the first 120 zones have a uniform width of $5.4\times 10^9$ cm, corresponding to roughly 3 zones per pressure scale height in the isothermal atmosphere of the supergiant. 
The remaining radial zones are gradually expanded, with a width $\Delta_{i+1} = 1.015 \times \Delta_i$, out to roughly twice the binary separation. 
The actual inner boundary imposed in the simulation, representing the photosphere of the supergiant, is set in the zone with the effective potential closest to the chosen surface potential of the star $\Phi_{sg}$.  Zones inside of this radial boundary are not used in the simulation.  To cover a larger range in stellar radii of the more distorted stars, the constant zone spacing is used in the first 170 (252) zones of the \textit{Intermediate} (\textit{Roche Lobe}) geometry with somewhat faster grid expansions in the outer grid to keep the outer boundary at two binary separations.

\subsection{Stellar Wind\label{subsec:Wind}}

The radiatively driven acceleration of the stellar wind from the supergiant is modeled using
a parameterized version of the formalism developed by \citet{cak}, often referred to as CAK theory.
The radial acceleration is given by:
\begin{equation}
a_{rad} = \left( {L_{sg}\over4\pi r^2_{sg} c}\right) J_{CAK} \left( {1\over \rho v_{th}} {dv\over dr}\right)^\alpha K_{FD}.
\label{eqn:cak}
\end{equation}
The first term in parentheses is the photon momentum flux at a distance $r$ from the supergiant with a luminosity of $L_{sg}$.
The radial velocity and mass density in the wind is given by $\rho$ and $v$.
The thermal velocity in the wind, $v_{th}$, is assumed constant.   
A finite disk correction factor, $K_{FD}$, is included to account for the finite size of the star when 
close to the stellar surface \citep{FriendAbbott}.
We treat the constants $J_{CAK}$ and $\alpha$ as parameters that can be adjusted to produce a desired wind speed profile \citep{manousakis2012}.  
 As a result, our models do not depend on the value of $L_{sg}$ because it is essentially absorbed into the coefficient of $a_{rad}$ that we adjust to create a stellar wind with the desired mass loss rate and terminal velocity.
The radiative acceleration is computed on the supergiant grid where the radial velocity gradient is easily computed and those acceleration vectors are linearly interpolated onto the neutron star grid.  The radiative acceleration is set to zero in close proximity  to the 
neutron star 
($r_{ns} < 4\times 10^{11}$ cm \added{or about 80\% of the radius of the neutron star grid}) where the gravitational acceleration due to the neutron star could lead to an unphysically large value of $a_{rad}$.

\begin{figure}[ht!]
  \centering
  \plotone{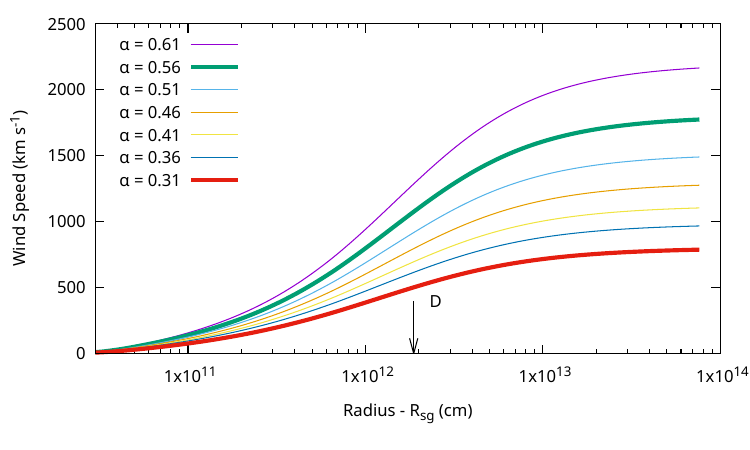}
  \caption{The radial wind profile for different values of $\alpha$ for a spherically symmetric star.  The value of $J_{cak}$ is adjusted to keep the mass loss rate the same for all models.  The two thick lines represent the \textit{Slow} and \textit{Fast} wind models used in the binary simulations. The arrow marks the location of the neutron star orbit.
  \label{fig:windprofile}}
\end{figure}

In general, the wind speed scales with $\alpha$, while the mass loss rate scales with $J_{cak}$, although they are not independent parameters.  Figure \ref{fig:windprofile} shows the wind speed profile as a function of $\alpha$, adjusting $J_{cak}$ to maintain the same mass loss rate of $\sim 10^{19}$ g s$^{-1}$.  These profiles are well fit with the standard $\beta$-law function, $v_\infty (1.0 - R/r)^\beta$, with $\beta$ typically about 0.70.  
At slow wind speeds the profile is not well fit by the $\beta$-law function at large radii, but is in general a good fit
in the vicinity of the orbit of the neutron star.

\begin{deluxetable*}{cc|ccc|r}[!ht]
\label{tab:names}
\tablecaption{Simulation Parameters}
\tablewidth{15pt}
\tablehead{
\colhead{} & 
\colhead{} & 
\colhead{\textit{Spherical}} & 
\colhead{\textit{Intermediate}}  &
\colhead{\textit{Roche Lobe}}  &
\colhead{$v_\infty$ } 
}
\startdata
\textit{Fast}  & & SpF & InF & RLF  & 1,700 km s$^{-1}$\\
\textit{Slow}  & & SpS & InS & RLS  & 800 km s$^{-1}$ \\
\hline
$R_{sg}/R_\odot$ && 26.1 & 30.2 & 31.7 \\
$Fill$ & & .859 & .963  & 1.00 \\
\enddata
\end{deluxetable*}

Past observations of Vela X-1 found a terminal wind speed of $v_\infty \sim 1700\,{\rm km\,s^{-1}}$ \citep{1980ApJ...238..969D, 1984ApJ...282..245M}. However, more recent modeling of stellar spectra suggests that a slower wind speed of $v_\infty \sim 600\,{\rm km\,s^{-1}}$ is more accurate \citep{Gim_nez_Garc_a_2016}. This slow terminal wind speed is corroborated by self-consistent modeling of the wind acceleration \citep{SANDER}.
Therefore, we ran simulations with two different terminal wind speeds 
referred to as \textit{Slow} ($\sim 800 \,{\rm km\,s^{-1}}$) and \textit{Fast} ($\sim 1700\,{\rm km\,s^{-1}}$). 
Combining these two wind models with the three stellar geometries gives us six models with nomenclature shown in Table \ref{tab:names}. 

The inner radial boundary conditions on the supergiant grid are meant to represent the base of this wind where the flow is still highly subsonic.  This boundary surface is defined by a chosen value of the effective potential, $\Phi_{sg}$.  The velocity at this boundary is set to zero and the density is fixed at $2\times 10^{-11} {\rm g\, cm}^{-3}$.  If this surface density value is set significantly higher, the first several radial zones settle into an isothermal atmosphere with exponentially decreasing density with radius.  The acceleration of the wind then begins from a higher radius/lower density corresponding to the mass loss rate capable of being driven by the parameterized acceleration.  If this value is set too low, the wind becomes supersonic in the first one or two zones, resulting in a fast, low-density wind.

The flow time of the wind across the binary system, $D/v_\infty$, is on the order of several hours.
Given the gradual acceleration, it takes a simulation time of days to reach a steady state.  
In contrast, the flow time at the inner edge of the neutron star grid is measured in seconds.  We therefore calculate these models in stages.  Initially, just the supergiant grid is evolved until it reaches a (quasi-) steady state, which in practice takes about two orbital periods.  Then the neutron star grid is evolved, but without the inner 200 zones in order to evolve with a larger time step and speed convergence to a quasi-steady flow.  Finally, the complete system is evolved simultaneously, including the neutron star grid down to a radius of $R_{in}$, with sub-cycling on the neutron star grid to accommodate the smaller time step.

\subsection{Accretion Disk\label{subsec:Disk}}

\begin{figure*}[th!]
  \centering
    \includegraphics[width=\textwidth]{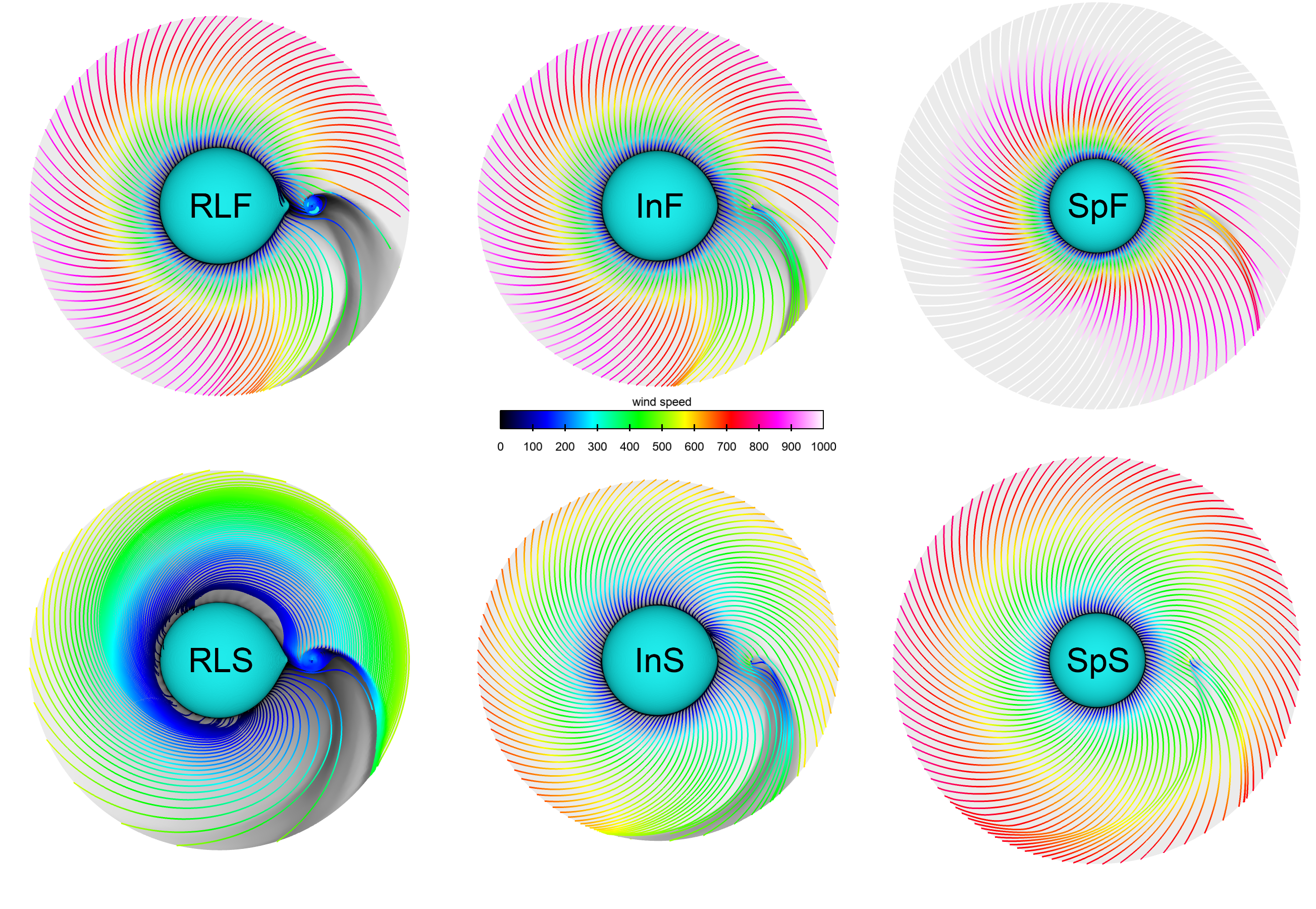}
    \caption{Streamlines in the equatorial plane showing the global wind dynamics of each simulation. The effects of orbital motion are more pronounced in the \textit{Slow} wind models. In the extreme case of the RLS model much of the wind in the equatorial plane does not escape the system.  Each model is shown at the same physical scale, with the differences in radial extent of the computational grids arising from slight variations in the radial grid spacing tailored for each model. The gas density is shown with a gray scale (high density is dark) and the wind streamlines are colored by wind speed.
    \label{fig:globalstreams}}
\end{figure*}

The formation of an accretion disk at small radii around the neutron star will only occur if radiative cooling can effectively remove thermal energy, allowing the orbiting shock-heated gas to collapse into a thin disk.
We implement optically-thin radiative cooling at a minimum level represented by bremsstrahlung radiation.  Higher cooling rates may be more realistic but lead to unresolved postshock cooling lengths that, in turn, lead to significant numerical errors in calculated energy losses.  
This is particularly relevant to the bowshock wrapping over the accretion disk as shown in Figure \ref{fig:vertIS}.
With higher cooling rates the postshock cooling region shrinks and the calculated energy loss becomes erroneously high.  
The result would be that the shock collapses to an isothermal shock on the leading edge of the disk with less thermal pressure in the wings of the bowshock to keep it extended above and below the disk.  We have constructed our models with an accretion disk (adapting wind density, spatial resolution, and cooling function) to avoid this regime of effectively isothermal shocks.

Assuming optically-thin cooling down to a fixed floor temperature is not appropriate for the interior of the disk, where higher temperatures are expected to prevail as energy diffuses vertically out of the disk.  To mimic the effect of disk temperature increasing with 
decreasing radius, we impose a floor temperature that scales with the local gravitational potential \citep{BandB}.  
This assumption provides a more realistic Mach number within the disk as well as generating
a vertical scale height in the accretion disk proportional to the radius within the disk, thereby maintaining a consistent resolution on the spherical computational grid. The value of this floor temperature is chosen to produce a vertical scale height of approximately two numerical zones in the disk region. 

Finally, as angular momentum is a key factor in the structure and dynamics of an accretion disk, we employ explicit conservation of angular momentum within each grid.  In the orbital plane, the disk flow is in the $\phi$ direction on the yin grid, which maps directly into the $\theta$ direction on the yang grid.  While not strictly conserved to machine precision, the angular momentum about the z axis is conserved across the yin-yang boundary to high precision in the orbital plane.  Outside of this plane, the accuracy is determined by the linear interpolation of the overlapping velocity vectors.

\section{Wind Structure} \label{sec:wind}

\begin{figure*}[!tbph]
  \centering
    \includegraphics[width=0.8\textwidth]{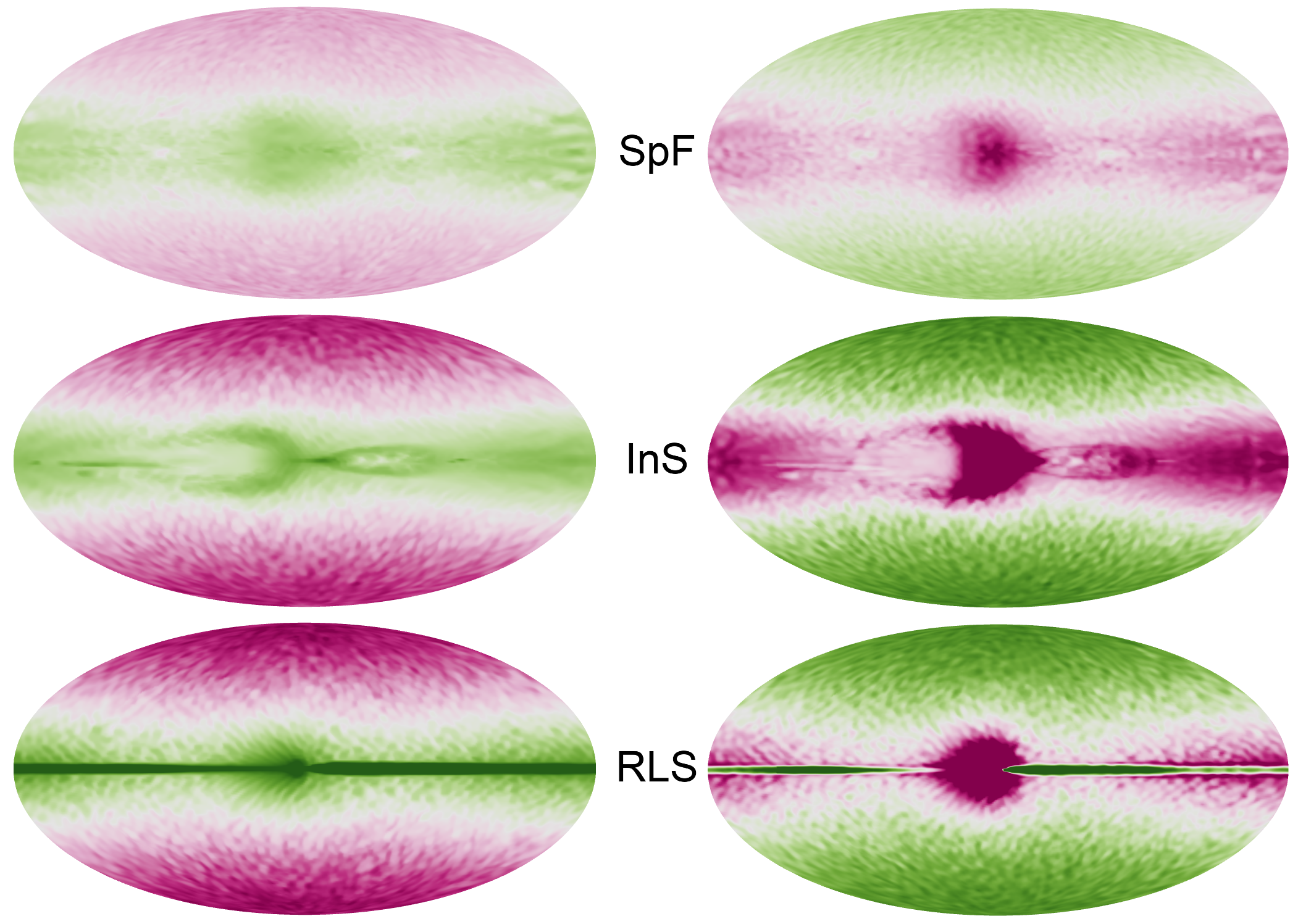}
    \caption{The velocity (left) and mass flux (right) of the distorted stellar winds in models SpF (top), InS (middle), and RLS (bottom) at a radius of $3 \times 10^{12}$ cm. The $L_1$ point is in the middle of each image.  Each is normalized to the spherical average for that model, with the color scale ranging from 0.4 (green) to 1.6 (red).
    \label{fig:massloss}}
\end{figure*}

The structure of the stellar wind is altered by the rotation of the binary system and co-rotating supergiant, the rotational and tidal distortion of supergiant, and the gravitational pull of the accreting neutron star.
If one uses the same wind-driving parameters ($J_{CAK}, \alpha$) for the three different stellar geometries, there are large variations in the resulting mass loss rates and wind speeds.  Instead, we chose to adjust the wind-driving parameters to produce a similar wind mass loss rate in all six models, 
and either a fast or slow wind speed.  We were only partially successful in this effort, with the global wind properties of each model shown in
Table \ref{tab:windparam}.  Note in particular that the wind mass loss rate varies by a factor of $\sim 5$ across the models, and since this sets the parameter scale for the density in the wind, the mass accretion rate will scale with this value.  The global terminal wind speed becomes a poorly defined quantity for the highly distorted winds, but we used an angle-averaged wind profile (scaling to the stellar radius at each angle) fit by 
a $\beta$-law profile to estimate a global $V_\infty$.

The resulting wind structure in the orbital plane is illustrated in Figure \ref{fig:globalstreams}.
For the \textit{Spherical} models with a supergiant well inside its Roche lobe, the stellar wind is nearly axisymmetric.
Aside from slightly altering the wind acceleration from the side of the supergiant facing the neutron star, the only effect of the accreting compact object is the tail of the accretion bowshock wrapping around the supergiant. 
As the supergiant approaches its Roche lobe, the wind becomes strongly enhanced along the line of centers of the binary star system and eventually becomes dominated by a dense tidal stream from the $L_1$ point to the neutron star.  
Comparing the three \textit{Fast} wind models, the wind speed in the equatorial plane systematically decreases as the supergiant approaches its Roche lobe.  The same trend is seen in the three \textit{Slow} wind models.
In the case of the RLS model, the equatorial wind is so slow that some streamlines are seen to fall back onto the supergiant

\begin{deluxetable*}{ccccccc}[!t]
\label{tab:windparam}
\centering
\tablecaption{Wind Parameters and $L_1$ Enhancement}
\tablewidth{5pt}
\tablehead{
\colhead{Simulation} & 
\colhead{$J_{cak}$} & 
\colhead{$\alpha$}  &
\colhead{$V_\infty$} &
\colhead{$\dot M_w$} & 
\colhead{$\dot M_{L1}$ } &  
\colhead{Enhancement}  \\
\colhead{} & 
\colhead{($\times 10^5$)} & 
\colhead{}  &
\colhead{(km s$^{-1}$)} &
\colhead{($\times 10^{19}$ g s$^{-1}$)} & 
\colhead{($\times 10^{16}$ g s$^{-1}$)} &  
\colhead{of $\dot M_w$ at $L_1$}
}
\startdata
     RLS & 5.00  & 0.42 & 820  & 1.37   & 66.7  & 18.85 \\
     InS & 5.50  & 0.36 & 700  & 0.455  & 5.71  & 4.86 \\
     SpS & 7.00  & 0.32 & 700  & 0.298  & 1.89  & 2.45 \\
     RLF & 1.42  & 0.59 & 1450 & 1.40   & 70.5  & 19.5 \\
     InF & 1.55  & 0.58 & 1500 & 1.13   & 5.07  & 1.74 \\
     SpF & 1.82  & 0.56 & 1410 & 1.14   & 4.64  & 1.58\\
\enddata
\end{deluxetable*}

To illustrate the 3D structure of the distorted wind, we 
visualize the speed and mass flux at a radius of $3 \times 10^{12}$ cm from the supergiant.  The impact of the varying wind speeds and surface geometry on the mass loss from the supergiant is shown in the right images in Figure \ref{fig:massloss}, which shows the mass flux through this spherical surface in a Mollweide projection centered around the $L_1$ point. The plots on the left of Figure \ref{fig:massloss} show the velocity through this same surface. 
All models show at least some enhancement of the mass flux in the vicinity of the $L_1$ point, as
quantified by the $L_1$ enhancement values listed in Table \ref{tab:windparam}.
Even the SpF model, which represents the most spherically symmetric supergiant of our simulations, has 
an enhanced wind in the vicinity of the $L_1$ point.
All six models show the same general structure of a fast, low density wind in the polar regions and a slow, high density wind in the equator.  This equatorial enhancement is due to the rotation of the supergiant wherein the angular momentum of the wind deflects the wind toward the equator to produce the wind-compressed disk effect
\citep{1993ApJ...409..429B,OCB1994}.  However, we note that including a non-radial component of $\vec a_{rad}$ may 
diminish this wind deflection \citep{noWCD}.
This equatorial enhancement is stronger for slow winds
and for stars closer to filling their Roche lobe.  
This effect becomes most extreme for the RLS model, where the wind in the equatorial plane is, in some places,
falling back in toward the supergiant as seen in 
Figure \ref{fig:globalstreams}.  
This low or negative radial velocity of the wind produces the linear feature along the equator seen in the RLS model of Figure \ref{fig:massloss}.

We quantify the mass flux flowing through the $L_1$ point, $\dot M_{L1}$, by summing up the mass loss rate through a solid angle of 0.032 steradians centered on the L1 point.  We then define an $L_1$ enhancement as the ratio of $\dot M_{L1}$ and the fraction of a spherical $\dot M_w$ that would have flowed through that same area.  The resulting values are given in Table \ref{tab:windparam}. 
As expected, the $L_1$ enhancement increases as the supergiant approaches filling its Roche lobe.
For the \textit{Spherical} models, this enhancement is relatively minor but increases as the surface of the supergiant approaches its Roche lobe.  
For the \textit{Roche Lobe} models, the mass loss from the supergiant in the vicinity of the $L_1$ point
is dominated by the tidal stream.  We ran a separate model with the \textit{Roche Lobe} geometry but with the radiative acceleration set to zero.  The resulting tidal stream was virtually identical to the RLF and RLS models.

\begin{deluxetable*}{ccccccc}[!ht]
\label{tab:gradients}

\tablecaption{Wind Properties at the orbit of the Neutron Star}
\tablewidth{5pt}
\tablehead{
\colhead{Simulation} & 
\colhead{$R_{acc}$} &
\colhead{ $\epsilon_\rho$} &
\colhead{$-\epsilon_v$} &
\colhead{$\dot{M}_{HL}$} &
\colhead{$v$} &
\colhead{$\theta_w$} \\
\colhead{} & 
\colhead{($\times 10^{11}$ cm) }&
\colhead{} &
\colhead{} &
\colhead{($\times 10^{16}$ g s$^{-1}$)}&
\colhead{(km s$^{-1}$)}&
\colhead{}
}

\startdata
     RLS & 10.1  &       &       & 67.   & 217 & 70$^{\circ}$ \\
     InS & 3.82  & 0.263 & 0.120 & 4.27  & 313 & 50$^{\circ}$\\
     SpS & 2.74  & 0.116 & 0.004 & 0.71  & 419 & 32$^{\circ}$\\
     RLF & 2.66  &       &       & 2.6   & 424 & 23$^{\circ}$ \\
     InF & 1.19  & 0.066 & 0.018 & 0.39  & 636 & 18$^{\circ}$\\
     SpF & 0.99  & 0.035 & 0.005 & 0.27  & 697 & 18$^{\circ}$\\
 \enddata
\end{deluxetable*}

The starting assumption in BHL theory is that the upstream flow is uniform in both density and velocity, thus by definition there is no net angular momentum flux flowing through the upstream accretion cylinder defined by $\pi R_{acc}^2$.  However, the accreting flow 
from the wind in HMXBs is not uniform upstream and there may be a net angular momentum associated with the accreting flow.  
The deviation from a uniform upstream flow is often approximated in terms of normalized gradients transverse to the flow direction:
\begin{equation}
    \epsilon_\rho = R_{acc} \frac{\partial \,{\rm ln}\rho}{\partial x_\perp}, \quad \epsilon_v = R_{acc} \frac{\partial\, {\rm ln} v_\parallel}{\partial x_\perp},
    \label{eqn:epsilon}
\end{equation}
where $x_\perp$ is the coordinate direction perpendicular to the wind flow in the equatorial plane and $v_\parallel$ is the component of the relative velocity of the wind with respect to the neutron star that is aligned with the overall direction of the accreting wind.
The presence of such upstream gradients introduces angular momentum into the accretion flow and the possibility of forming an accretion disk.

We can use the properties of the distorted stellar wind in our models to estimate the 
magnitude of these wind asymmetries and their impact on the accretion dynamics and compare our results with assumptions made in previous studies of wind accretion in HMXBs \citep{ShapiroLightman,Ruffert1999,xustone}.
While the influence of the neutron star on the stellar wind makes it difficult to assess the relevant upstream parameters in terms of BHL theory, 
we can estimate the upstream wind parameters using a location in the orbit opposite the neutron star.  This will not include the effects of
a tidally enhanced wind, but it does account for the rotational distortion of the wind and the Coriolis force.  
We extract the wind velocity from the opposing point in orbit to compute an accretion radius, $R_{acc}$, and the density to compute a theoretical mass accretion rate, $\dot M_{HL}$.  The Mach number of the wind at the distance of the neutron star is $> 10$ for all models.  
We then use the angle of the wind at the orbit of the neutron star, $\theta_w$ as measured from the radial direction, to estimate the gradients in density and velocity perpendicular to the local flow, $\epsilon_\rho$ and $\epsilon_v$, respectively.   Note that the velocity gradient is opposite to the density gradient, as the side that is farther downwind has a higher velocity and a lower density. The resulting accretion parameters are provided in Table \ref{tab:gradients}
 and can be compared with estimates for several HMXBs compiled by \cite{xustone}.
We do not include estimates of the gradients for the \textit{Roche Lobe} models as they are larger than one and not linear.  We include estimates 
of the accretion radius and BHL accretion rate for the \textit{Roche Lobe} models only as a reference point.

The upstream density gradients are higher for the \textit{Slow} wind models and when the supergiant is closer to filling its Roche lobe. 
Our \textit{Spherical} models, with a roughly spherical supergiant, produce accretion radii and upstream gradients comparable 
to values calculated by \citet{xustone} for Vela X-1 assuming a similar fast or slow wind.
We estimate an accretion radius in our 3D wind simulation roughly 50\% larger in our SpF model compared to their calculation, while 
our \textit{Slow} wind model has an accretion radius that is only 65\% of their calculated value.
We find an upstream gradient of 0.035 (0.116) compared to their analytic calculation of 0.01 (0.155) for a fast (slow) wind.  
\citet{xustone} ran 3D simulations of wind accretion for Vela X-1 assuming a fast wind, which corresponds closely with our 
SpF model.  Our InS model has a relatively large upstream gradient of $\epsilon_\rho = 0.263$ and might be expected to
behave more like their simulation of OAO 1657-415.  For that system they assume a very slow wind and calculate a value of 
$\epsilon_\rho = 0.44$.

\begin{figure*}[tbh!]
  \centering
    \includegraphics[width=0.8\textwidth]{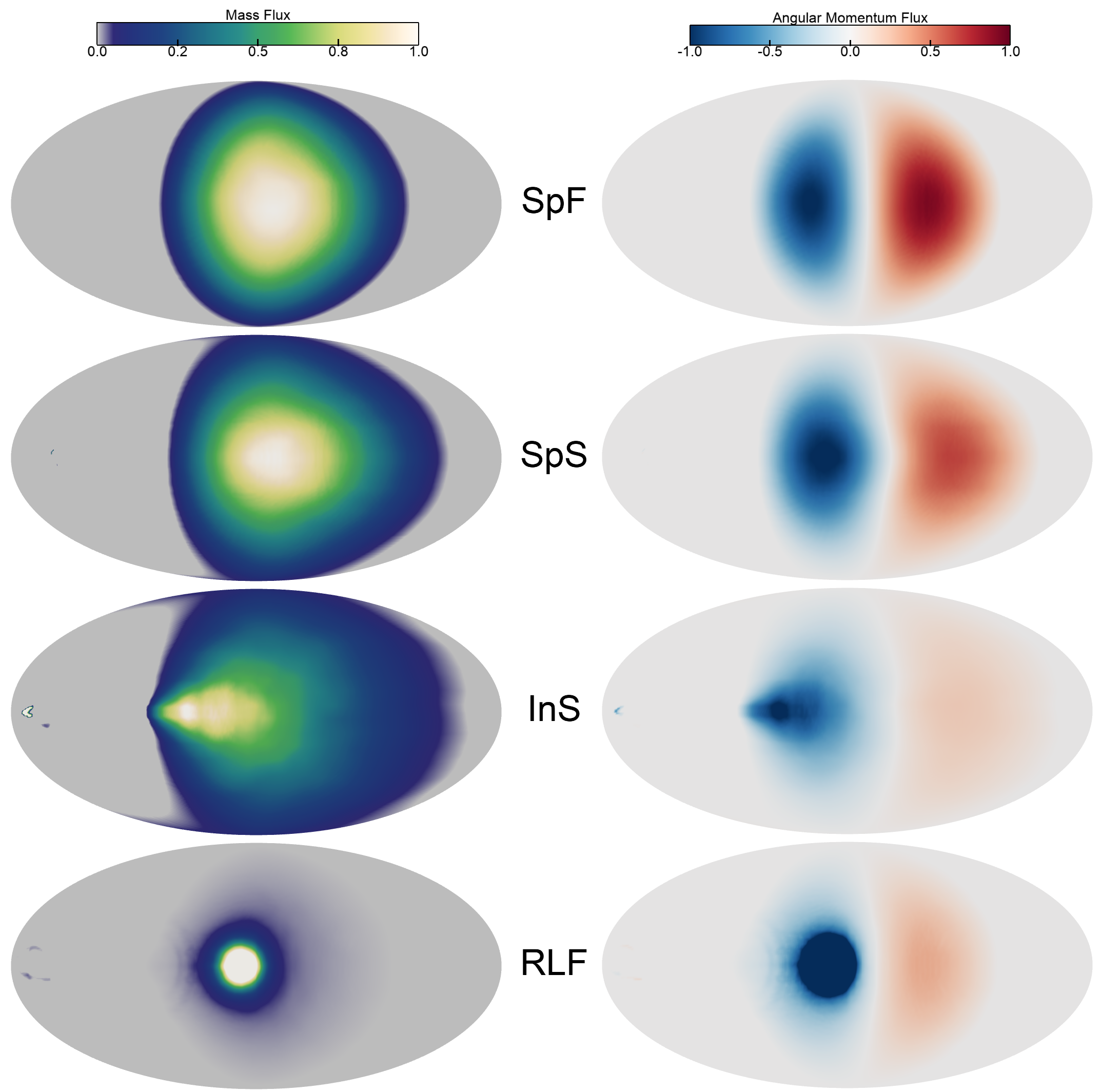}
  \caption{Mollweide projections of the flux of mass (left) and angular momentum (right) 
  into the neutron star grid for the SpF (top), SpS, InS,
  and RLF (bottom) models. The small artifacts on the left side of these projections represent flux into the simulation space from filaments within the trailing accretion wake. Each image is normalized to the maximum flux,
  although the maximum is reduced by an order of magnitude in the RLS model in order to show features beyond the core of the tidal stream.
  \label{fig:accmolls}}
\end{figure*}

To illustrate the wind asymmetries that affect accretion onto the neutron star and to compare our wind calculation with the complementary method used in \cite{elmellah2019}, we show the flux of mass and angular momentum through the
outer surface of the neutron star grid in Figure \ref{fig:accmolls}.  Our \textit{Spherical} models, with a roughly spherical supergiant, 
correspond to the LF (fast wind) and HS (slow wind) models presented in \cite{elmellah2019}, although they use different
values for the mass of the neutron star.  The projections for our SpF model are visually very similar to those shown 
in \cite{elmellah2019} for their fast wind model, confirming their method of calculating trajectories from a spherical surface when the supergiant is deep within its Roche lobe. The mass being transferred is biased toward the leading side of the neutron star as it orbits the supergiant, and the angular momentum flux is roughly symmetric. 

The flux of angular momentum in our SpS model becomes more dominated by positive values, as expected for larger upstream gradients produced by a slower wind.  The differences between our SpF and SpS models for angular momentum flux are very similar to the 
differences between the LF and HS models of \cite{elmellah2019}.  The mass flux, however, does not have as much of a 
difference between the SpF and SpS models as seen for the LF and HS models.

In the InS model the mass flux becomes more concentrated to the equatorial plane, with the strongest mass flux shifting to
the trailing side of the $L_1$ point.  This is the result of the enhanced wind coming from the $L_1$ region and approaching 
the neutron star from the trailing side of the orbit.  A clear dominance of the flux of positive over negative 
angular momentum is apparent in the InS model.  For the RLS model the fluxes are dominated by the tidal stream.  The images shown 
in Figure \ref{fig:accmolls} for the RLS model have saturated the flux in the stream in order to show the surrounding structure.

\section{Accretion Dynamics} \label{sec:accretion}

The dynamics of the accretion flow onto the neutron star companion fell into three different categories, with characteristics given in
Table \ref{tab:mf}.  The SpF and InF simulations, due to their fast wind and correspondingly small accretion radius, possess the most uniform upstream flow and accrete via a quasi-steady bowshock as in idealized BHL accretion models.  The SpS and InS simulations have larger upstream gradients due to their slower wind speeds, and while they do form an accretion bowshock in the wind, the postshock flow forms a small, thin wind-captured disk \citep{elmellah2019}.  Finally, both simulations with a supergiant filling its Roche lobe (RLF and RLS) are dominated by a RLO tidal stream along the line of centers that feeds directly into an accretion disk.  The mass accretion rate in the four models with an accretion
disk are all around $\sim 3\times 10^{16} \,{\rm g\, s^{-1}}$, although as we explain in Subsection \ref{subsec:RLO} the expected mass accretion rate in the 
\textit{Roche Lobe} models is more likely around $\sim 3\times 10^{17} \,{\rm g\, s^{-1}}$.  The wind accretion models have a substantially smaller mass accretion rate.

\begin{deluxetable}{ccccc}[!ht]
\label{tab:mf}
\centering
\tablecaption{Accretion Rates}
\tablewidth{5pt}
\tablehead{
\colhead{Simulation} & \colhead{$\dot M_{acc}$}                &  \colhead{Disk Width}            & \colhead{$R_{acc}$} \\
\colhead{}           & \colhead{($\times 10^{16}$ g s$^{-1}$)} &  \colhead{($\times 10^{11}$ cm)} & \colhead{($\times 10^{11}$ cm)} 
}
\startdata
     RLS & 6.0   &  6.0  & 10.1 \\
     RLF & 3.0   &  4.6  & 2.66 \\
     InS & 4.0   &  1.4  & 3.82 \\
     SpS & 1.6   &  0.6  & 2.74 \\
     InF & 0.14  &  no disk & 1.19 \\
     SpF & 0.032 &  no disk & 0.99 \\
\enddata
\end{deluxetable}

\begin{figure*}[tbh!]
\centering
    \plotone{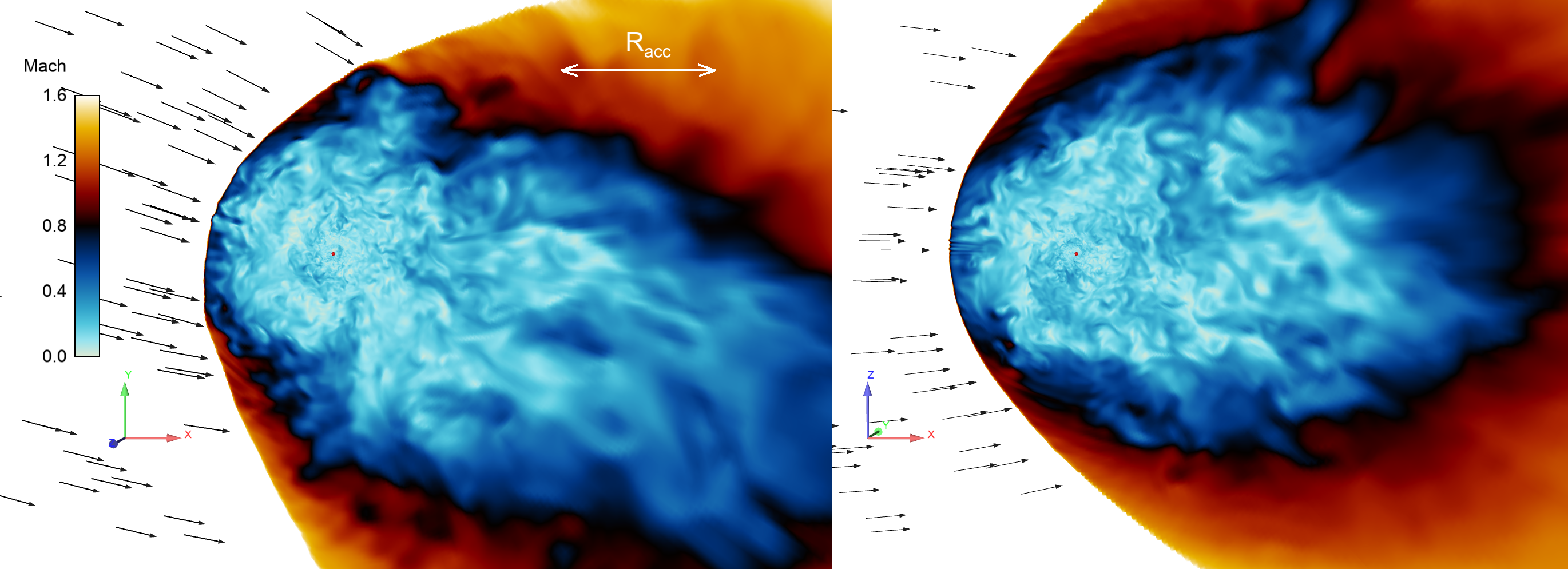}
    \caption{Wind accretion bowshock in the SpF model in the equatorial plane (left) and in the perpendicular plane through the line of centers of the binary (right).  The post shock gas is colored by the local Mach number to illustrate the turbulent, subsonic accretion behind the bowshock. The inner accreting surface is marked by a red sphere. Velocity vectors are shown upstream of the shock to illustrate the direction of the accreting flow.
    \label{fig:DFbowshock}}
\end{figure*}

For the \textit{Spherical} and \textit{Intermediate} models we ran the simulations long enough to reach a roughly quasi-steady state.  This was determined both by the mass accretion rate onto the neutron star reaching a relatively constant value and in the simulations with a disk, evolving until the total mass and angular momentum in the disk were relatively constant.  In some cases we accelerated this process by 
artificially adding mass to the disk.  Despite adding mass to the disk, we were not able to reach a self-consistent quasi-steady state for the entire disk in the \textit{Roche Lobe} models.

\subsection{Bondi-Hoyle-Lyttleton Accretion\label{subsec:BHL}}

The \textit{Fast}-wind models InF and SpF most closely resemble the canonical picture of wind accretion described by \cite{davidsonostriker},
albeit with a bowshock in the wind.
The stellar wind is decelerated at a bowshock on the scale of the accretion radius, and the shocked gas gravitationally accretes 
onto the neutron star.  These two models have the smallest value of $\epsilon_\rho$, reflecting the relatively uniform upwind flow
as a consequence of the fast wind.
Both of these models use the full extent of the radial domain of the neutron star grid, with inner grid boundaries of 
$R_{in} = 7.37\times 10^{8}$ cm (InF) and $R_{in} = 1.10\times 10^9$ cm (SpF).  In units of the estimated accretion radii given in Table \ref{tab:gradients}, these are 0.006 and 0.011, respectively.
To avoid the effects of radiative cooling behind the bowshock, these wind accretion models were calculated assuming an adiabatic gas (with a floor temperature at $T_{eff}$). 
These models are characterized by quasi-steady accretion bowshocks, relatively constant mass accretion rates, and negligible accreted angular momentum.

\begin{figure}[tbh!]
\centering
    \plotone{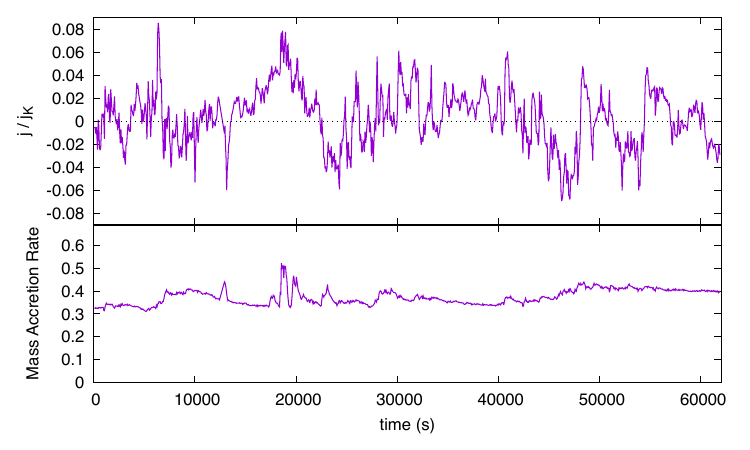}
    \caption{ The time evolution of the accretion through the inner boundary in the InF model.  The top panel shows the 
    specific angular momentum of the accreting gas relative to the specific angular momentum of a Keplerian orbit at that radius.  
    The bottom panel shows the mass accretion rate through this surface, normalized to the value of $\dot M_{HL}$ listed in 
    Table \ref{tab:gradients}.
    The time span shown represents the last 5\% of the simulation, when the model was evolved with the smallest value of $R_{in}$.
    \label{fig:IFam}}
\end{figure}

Figure \ref{fig:DFbowshock} shows our results of the SpF simulation in the form of a z-slice (equatorial plane) and a y-slice (perpendicular to the equator and along the line of centers) of the 3D grid colored by the Mach number of the flow. The bowshock is symmetric about the equatorial plane of the binary system and tilted slightly towards the negative y-axis due to the rotation of the binary system. 
The mass accretion rate is relatively steady as illustrated in Figure \ref{fig:IFam}, with an average of 0.12 $\dot M_{HL}$ for the SpF model and 0.36 $\dot M_{HL}$ for the InF model.  

The angular momentum accretion rate is very low, consistent with the lack of an accretion disk.  The specific angular momentum of the gas accreting through the inner grid boundary, shown in Figure \ref{fig:IFam}, varies from positive to negative with an
instantaneous value that is always much smaller than the specific angular momentum of a Keplerian orbit, 
$j_K = \sqrt{Gmr}$, at the inner edge of the computational grid.  
The time average over this span of the simulation (the end of the simulation when it was evolved with the smallest value of $R_{in}$) gives a value of $\langle j\rangle = 6\times 10^{-5} j_K$.  This is far less than the amount of angular momentum in the upstream flow. 
We can use the estimated transverse gradient $\epsilon_\rho$ to calculate the flux of angular momentum flowing through the
upstream accretion cross section of $\pi R^2_{acc}$ to find an average specific angular momentum in the accreted gas of
\begin{equation}
    j_{up} = \frac{\dot J}{\dot M_{HL}} = \frac{\epsilon_\rho}{4} v_{rel} R_{acc}.
\end{equation}
For the InF model this gives an \added{upstream value of $j_{up} = 0.3 j_K$, far greater than the measured value of $\langle j\rangle = 6\times 10^{-5} j_K$.}
The same result is found for the SpF model, where the measured time average of $-1.5\times 10^{-5} j_K$ is much smaller than the
expected value based on the upstream flow of $0.12\, j_K$.  
The extremely small accreted angular momentum in these wind accretion models supports the argument put forward by 
\citet{DaviesPringle} that the accretion flow will adjust to cancel out any net angular momentum.  While their argument was based 
on the assumption of accretion through a 'tail', the concept can be applied to argue that the bowshock will adjust to minimize the angular momentum in the accreting postshock flow.

The accretion bowshock can be characterized by the stand-off distance of the bowshock: the distance from the accretor to the leading point of the bowshock. For the SpF model, this distance is $0.95R_a$, and for the InF model, this distance is $0.86R_a$. While the opening angle of the bowshock is poorly defined in the vicinity of the accretor, at a distance of several $R_a$ downstream the opening half-angle gradually decreases to a roughly constant $41^{\circ}$ in the SpF simulation and $40^{\circ}$ in the InF simulation. 

These results are qualitatively different from 3D simulations of BHL \citep{blondinraymer,xustone}.
The stand-off distance is much larger and the mass accretion rate is much smaller when 
comparing our wind accretion models against their BHL models with a Mach number of 10 and an accretor radius of 0.01 $R_a$.
The bowshock stand-off distance is $\sim 0.15R_a$ in both previous studies and the mass accretion rate is $\sim 0.6\dot{M}_{HL}$.
We note that our method of approximating $R_a$ may underestimate the effective value, but not by enough to explain the difference
in the stand-off distance.
The significantly larger stand off distance and smaller mass accretion rate may be attributed to the turbulent post shock flow illustrated in Figure \ref{fig:DFbowshock}.
While previous results of BHL accretion displayed a laminar accretion flow and exhibited an increase in Mach number as the accreting flow approached the inner accreting boundary, our simulations show a turbulent flow with a Mach number that approaches zero toward the surface of the accretor.  This added turbulent energy density acts to both reduce the net influx of mass and hold the bowshock off at a larger radius.  

\begin{figure*}[!tbph]
  \centering
  \includegraphics[width=0.8\textwidth]{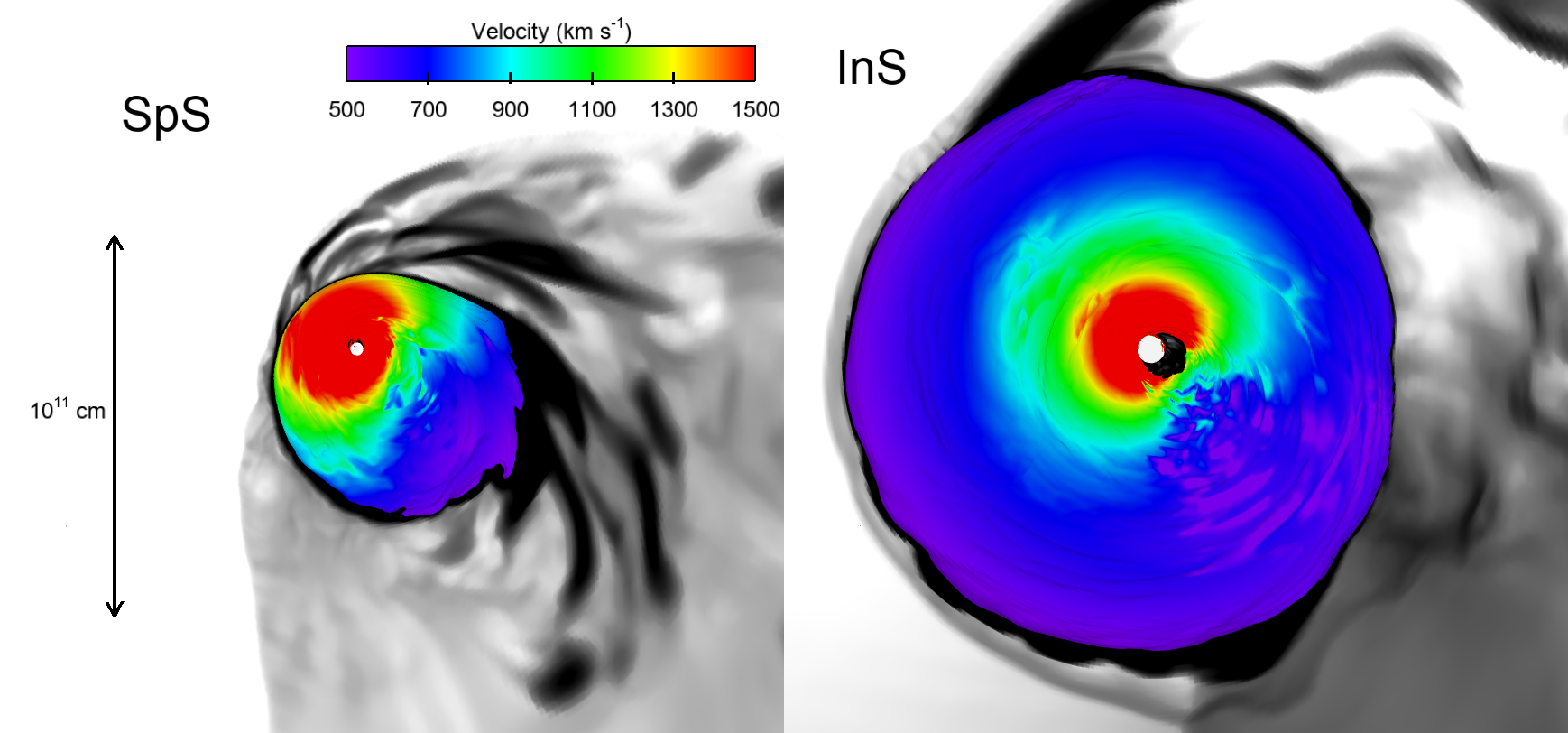}
  \caption{Comparison of the wind-captured accretion disks in the SpS (left) and InS (right) models shown with the same length scale
  given by the double arrow.
  \label{fig:DSandIS}}
\end{figure*}

It is known that density variations in preshock flow will generate post shock turbulence \citep{PhysRevE.105.065206}.
Moreover, it is known that the winds from OB supergiants are clumpy based on both observation \citep{2008AJ....136..548L} 
and theory \citep{1980ApJ...241..300L,1984ApJ...284..337O}.  
The effects of this wind clumping on wind accretion in HMXBs was investigated by \citet{elmellah2018}.  Their models show some
sign of turbulence, but there may be insufficient distance between the bowshock and the accreting surface in their simulations
for this turbulence to 
fully develop and cause a back-reaction on the flow.  In their case the inhomogeneities are on a scale slightly less than $R_{acc}$.
In our simulations the turbulence is fed by density inhomogeneities in the un-shocked stellar wind on scales at least 3 times smaller 
than seen in \citet{elmellah2018}. 
The origin of these inhomogeneities in our simulations is driven primarily by the time and spatial dependence of the wind 
launching off the surface of the supergiant.  This variability traces back to sound waves in the subsonic region of the photosphere
and the fact that our distorted stellar surface is represented numerically by discrete steps in radius.

The simulations presented by \cite{xustone} with upstream gradients were also found to generate turbulence through an unsteady
asymmetric bowshock.   They also note that the flow could become unsteady when the upstream wind is sufficiently clumpy.
The spatial scale of the turbulence in their models is larger than seen in Figure \ref{fig:DFbowshock},
consistent with the source attributed to an unsteady bowshock as opposed to small-scale density inhomogeneities perturbing the bowshock in our simulations.  Nonetheless, they find that for a sufficiently small accretor radius the mass accretion rate is suppressed in the presence of postshock turbulence.  Our SpF and InF simulations have an effective upstream gradient comparable to that used in the models of \cite{xustone}, but exhibit a
remarkably steady bowshock.  \cite{xustone} ran a simulation of Vela X-1 including the Coriolis force.  They did not observe 
the time-variable bowshock as in their BHL models and suggested that the Coriolis force may help stabilize the wind bowshock.

\subsection{Wind-Captured Disk Accretion}

The \textit{Slow} wind simulations SpS and InS also accrete from the stellar wind flowing through a bowshock, 
but the increased transverse gradients lead to significant angular momentum behind the bowshock and 
the formation of a thin accretion disk
as shown in Figure \ref{fig:DSandIS}. Comparing the \textit{Fast} and \textit{Slow} wind models, the data in Table \ref{tab:gradients}
suggests a  value of $\epsilon_\rho \gtrsim 0.1$ is needed to form a wind-captured disk.
This value may depend in part on the inner radius of the simulation grid \citep{xustone}, which is
$R_{in}/R_{acc} = 0.006$, 0.011 for the SpS and InS simulations, respectively.

\begin{figure}[!tbph]
  \centering
    \plotone{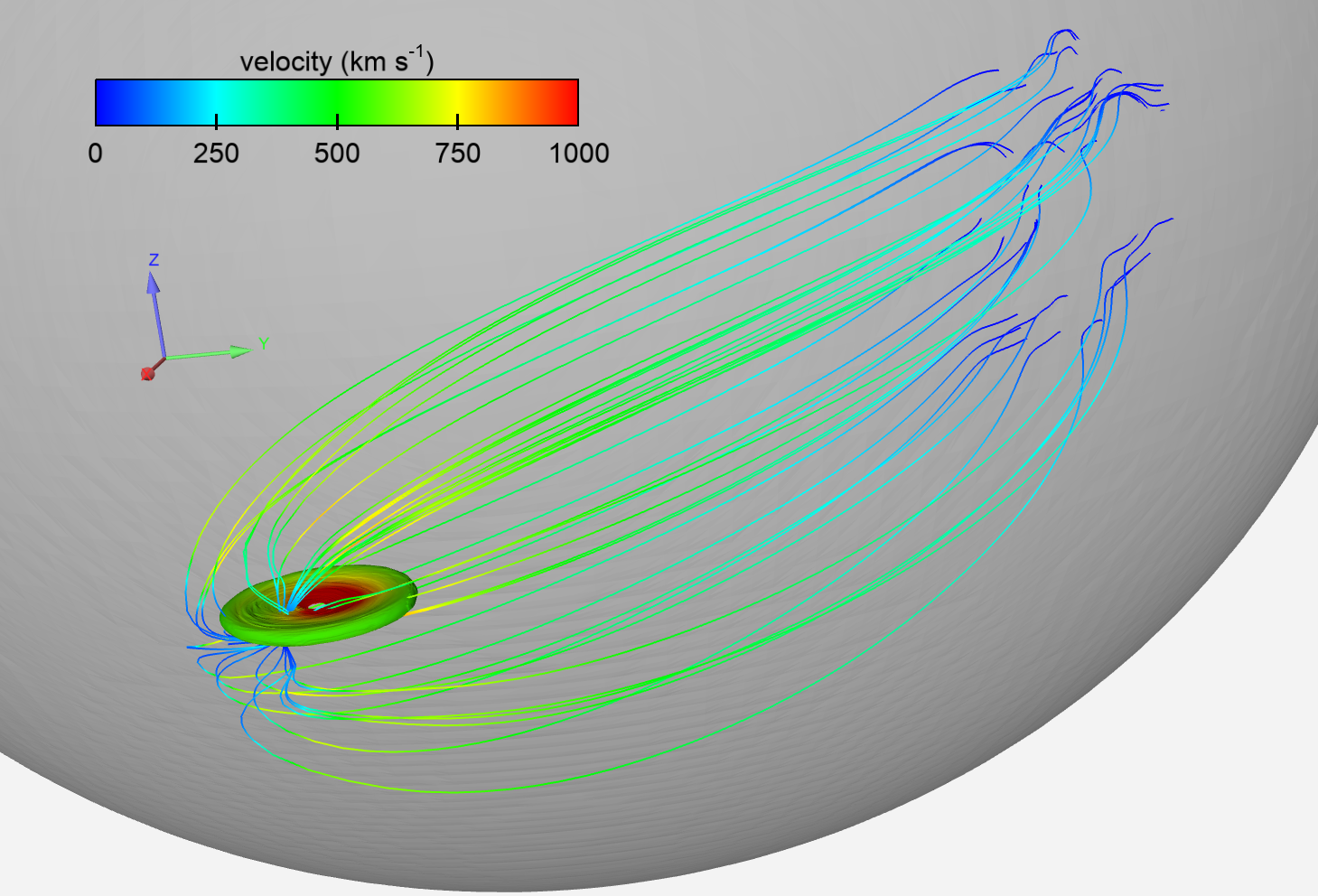}
    \caption{Streamlines of gas that end in the accretion disk in the InS model.  The streamlines begin at subsonic speeds in the 
    photosphere of the supergiant, reaching a maximum just before crossing the bowshock and eventually merging with the accretion disk.}
    \label{fig:ISstreams}  
\end{figure}

The structure of this wind-accretion flow is illustrated in Figure \ref{fig:ISstreams} with streamlines of gas that eventually accrete onto the neutron star.  This accretion flow originates from a small region of the supergiant surface 
leading the neutron star in orbit, far from the $L_1$ point.  The flow is decelerated in a bowshock surrounding the disk and merges with the disk at all radii.
This is not the typical mass transfer disk where gas is fed in from the outer edge and transported through the disk; here the disk is continually fed at all radii.

Both of these simulations were evolved long enough to reach a roughly steady-state mass.  
This took $\sim 2\times 10^5\,{\rm s}$  for the smaller disk
in the SpS simulation.  Given the Courant constraint on the time step at the inner edge of the grid, this took eight million time steps. The disk in the SpS simulation has a steady-state mass of $\sim 10^{21}\,{\rm g}$, with a mass accretion rate of
$1.6\times 10^{16}\, {\rm g\,s^{-1}}$.  This implies a characteristic time 
of $6\times 10^4\,{\rm s}$  to build the disk.

For the larger disk in the InS simulation, the steady-state disk mass is $\sim 2\times 10^{23}\,{\rm g}$.  
This implies a characteristic time of $5\times 10^6\,{\rm s}$ to build the disk, which is far longer than that accessible
with our explicit hydrodynamical simulations.  To speed the time to a steady-state we added
mass to the disk at a couple of time intervals, guided by the rate of increase in disk mass.
The simulation was terminated once the disk mass remained at a constant value over the course of $10^5$ s.

\begin{figure}[!tbph]
  \centering
  \plotone{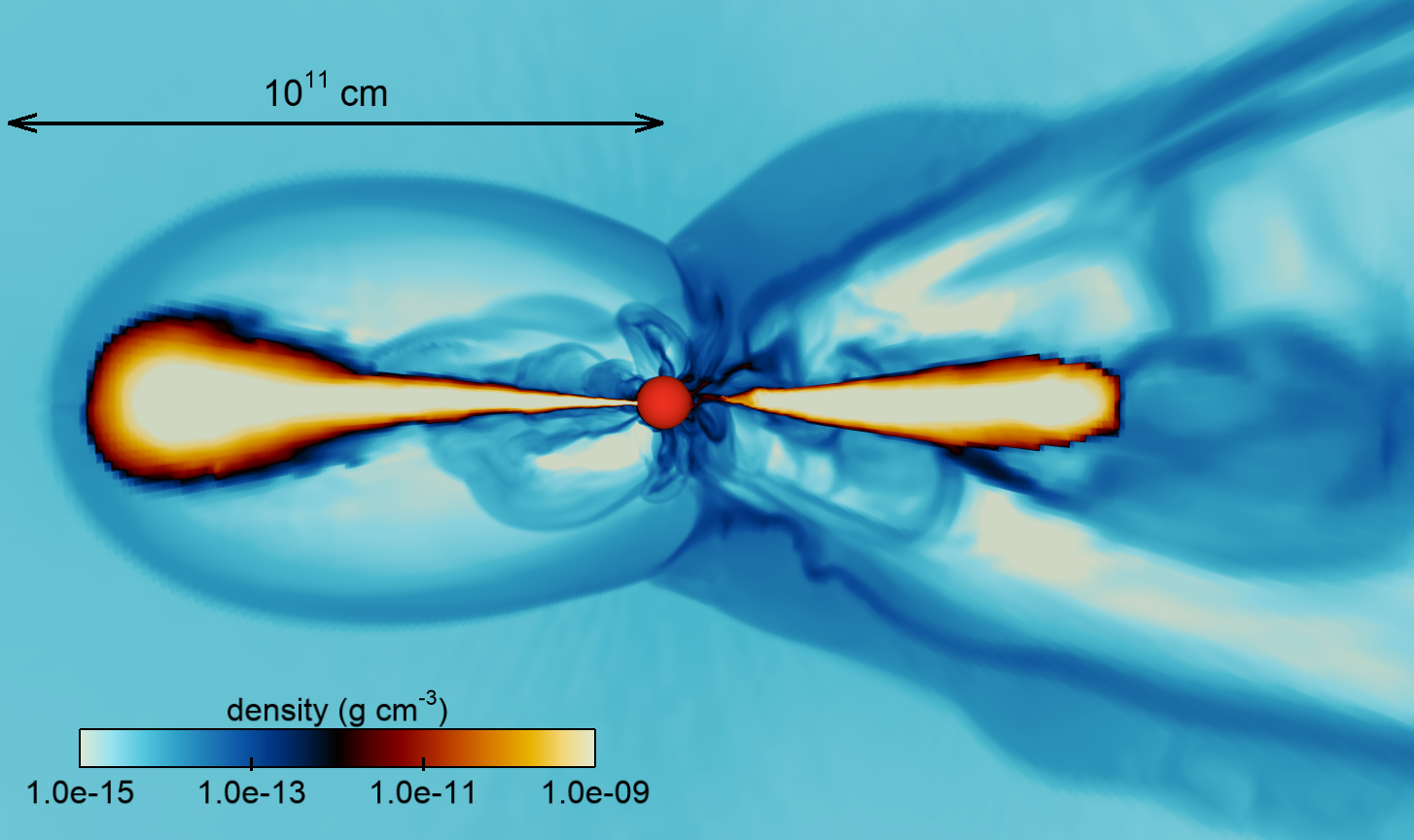}
  \caption{A vertical slice through the accretion disk in the InS model oriented with the supergiant on the left side.  The red sphere in the center marks the inner boundary of the computational grid.
  \label{fig:vertIS}}
\end{figure}

The structure of the disk in the InS model is shown with a vertical slice in Figure \ref{fig:vertIS}.
The disk is nearly circular and has a radius of roughly $0.2\,R_a$ in the InS model.
This is slightly larger than the bowshock stand-off distance of $0.15\, R_a$ seen in BHL simulations.  
The bowshock decelerating the wind is shaped by the large accretion disk
rather than the characteristic cone shape seen in the case of BHL accretion.
In this model the post shock cooling length on the leading surface is marginally resolved spatially with about seven numerical zones.
The presence of radiative cooling leads to a well-defined surface of the disk where the density drops from 
$10^{-12}\,{\rm g\,cm^{-3}}$ at the surface of the disk to $10^{-14}\,{\rm g\,cm^{-3}}$ in the hot gas above the surface.
The cooled, dense gas making up the disk exhibits a roughly constant opening angle of $\sim 10^{\circ}$ as a result of imposing a 
floor temperature proportional to the local gravitational potential.  

The disk in the SpS model is substantially smaller, with the leading edge facing into the wind at a radius of $0.07\,R_{acc}$.
In this case, the bowshock maintains the familiar conic shape downstream, although the stand-off distance is smaller than
we found in the BHL models.  This is presumably due to the lack of postshock turbulence in this model, although 
radiative energy loss in the shock-heated gas may contribute to a smaller bowshock.
The mass accretion rate for the InS model is consistent with the estimated $\dot M_{HL}$, 
but roughly twice the value of $\dot M_{HL}$ for the SpS model.

\subsection{Stream-Fed Disk Accretion\label{subsec:RLO}}

\begin{figure}[!tbph]
  \centering
  \plotone{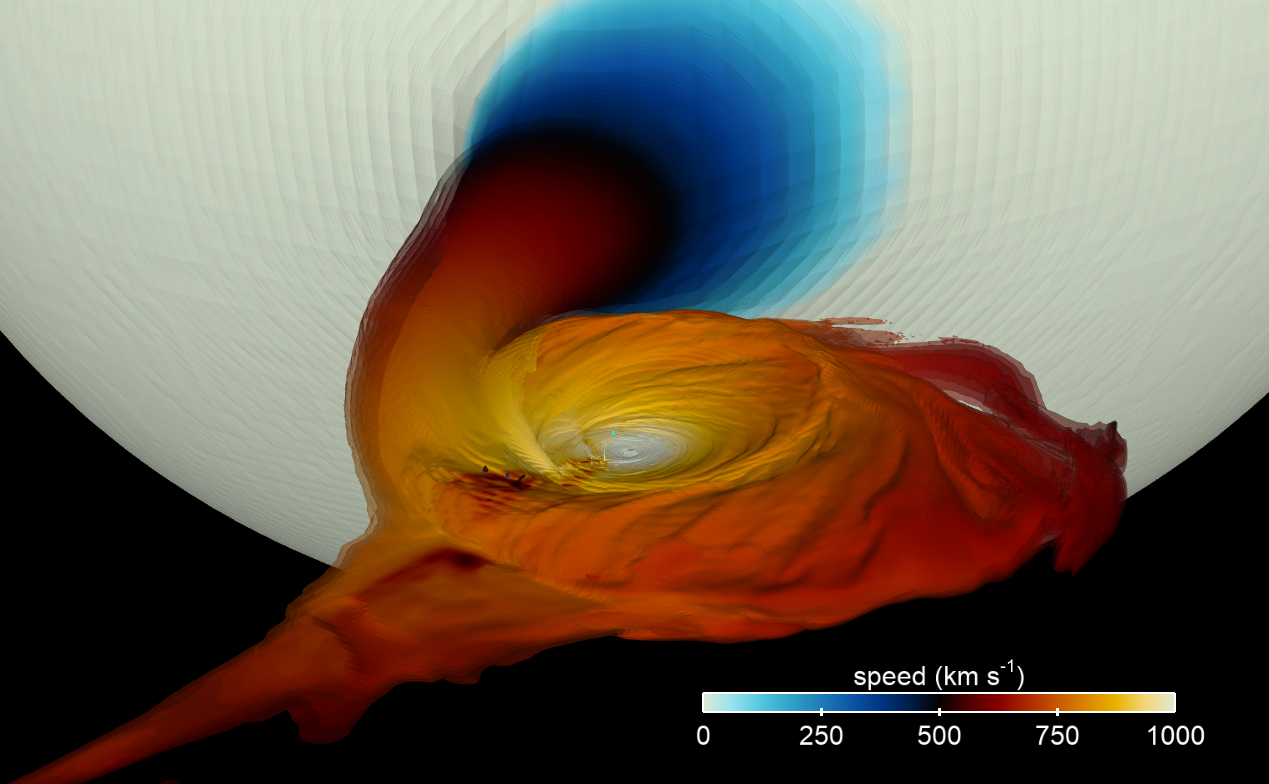}
  \caption{RLO feeding into a quasi-steady accretion disk in the RLF model.  The flow structure is illustrated with a series of semi-transparent density isosurfaces with values around $10^{-12}$ g cm$^{-3}$, colored by the flow speed.
  \label{fig:CFdiskisosurf}}
\end{figure}

In simulations with the supergiant filling its Roche lobe, the tidally-induced mass flux through the $L_1$ point feeds 
a tidal stream that merges with an accretion disk as shown in Figure \ref{fig:CFdiskisosurf}.  These models were first evolved 
using only the outer radial portion of the neutron star grid in order to use a large time step and evolve for several days.  This was enough time to form a thin, circular accretion disk.  The evolution was continued using the entire radial grid down
to $R_{in} = 1.9\times 10^9 \,{\rm cm}$.
The flow of mass between these stars is a complicated interplay between the wind, the tidal stream, and the accretion disk.

The wind impacting the outer edge of the disk facing towards the star and slightly leading in orbit contributes to a flaring of the outer disk.  The radial wind velocity is much smaller than the orbital speed in the RLS model, with the disk flaring more prominent on the disk edge leading in orbit.  In the RLS case, the wind is also impacting the tidal stream and driving a shock into it even before it reaches the disk.  The wind flowing over the disk can be seen to carry disk and stream gas downstream in a dense wake trailing the neutron star in orbit.  One can also see evidence of the wind interaction in the speed of the gas at the surface of the disk shown in 
Figure \ref{fig:CFdiskisosurf},
where discontinuous changes in velocity result from the accreting wind driving shocks into the disk.
One can see the sudden drop in flow speed in the stream as well as the vertical pinching of the stream down to a thin layer in the equatorial plane.  

\begin{figure}[!tbph]
  \centering
  \plotone{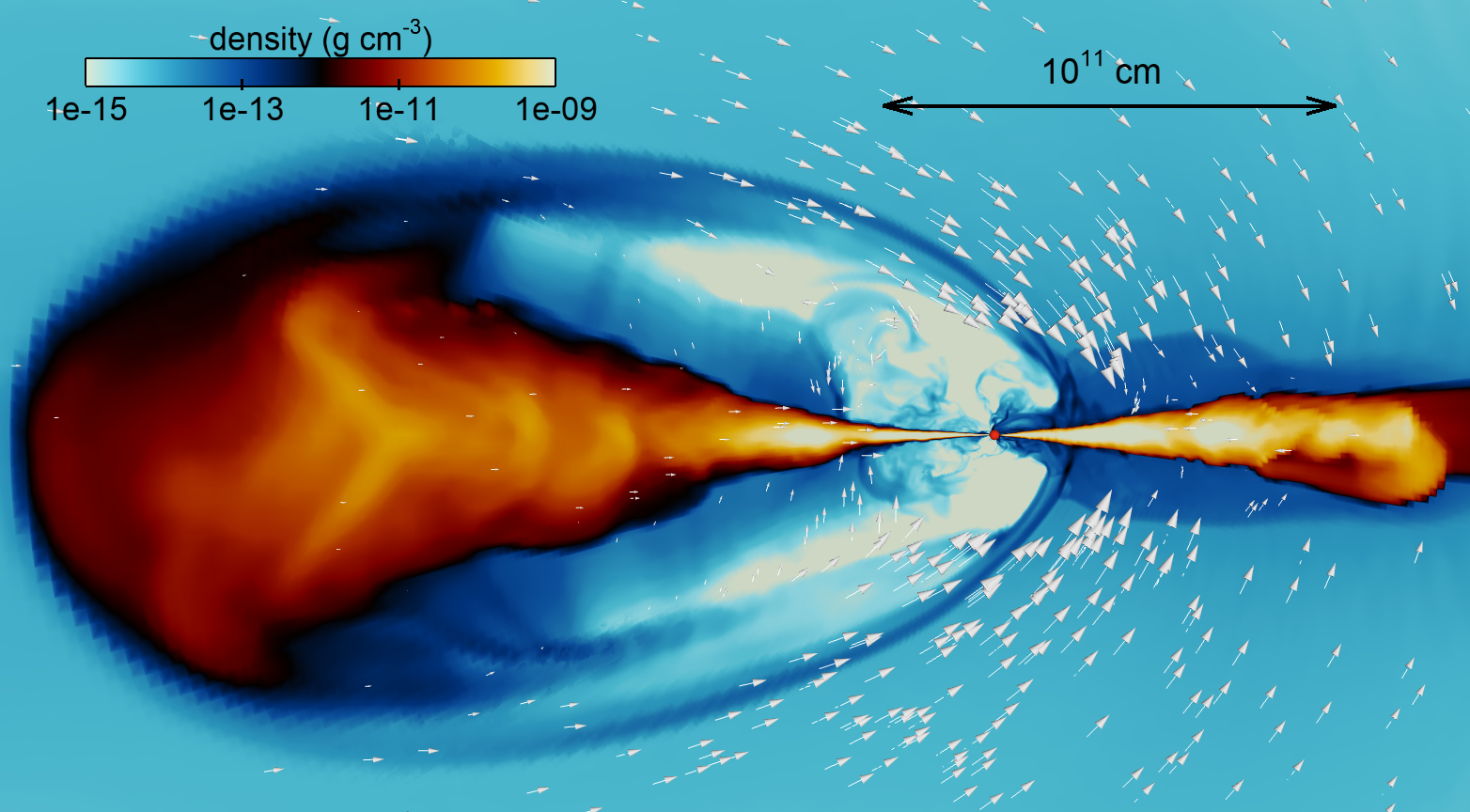}
  \caption{Vertical slice through the accretion disk in the RLF model oriented such that the left side is facing directly into the oncoming wind.  The white arrows show the velocity of the flow in this plane, with the vectors in the vicinity of the neutron star removed for clarity.  The leading edge of the bowshock on the left is a distance of $0.09 D$ from the neutron star. }
  \label{fig:CFvert}
\end{figure}

The interaction of the wind flowing into and over the disk is shown in Figure \ref{fig:CFvert} for the RLF simulation.
In contrast to the wind-captured disk models, the converging wind in these \textit{Roche Lobe} models closes off the bowshock such that the 
unshocked wind directly impacts the far side of the disk.
The inner part of the disk, from $\sim 4\times 10^{10}\, {\rm cm}$ down to $R_{in}$ has a roughly constant opening angle
of $\sim 10^{\circ}$ consistent with our imposed floor temperature near the neutron star.  The outer disk on the leading edge 
flares out to $\sim 30^{\circ}$ due to the interaction with the wind and to a lesser extent with the tidal stream.

\begin{figure*}[!tbph]
  \centering
  \includegraphics[width=0.8\textwidth]{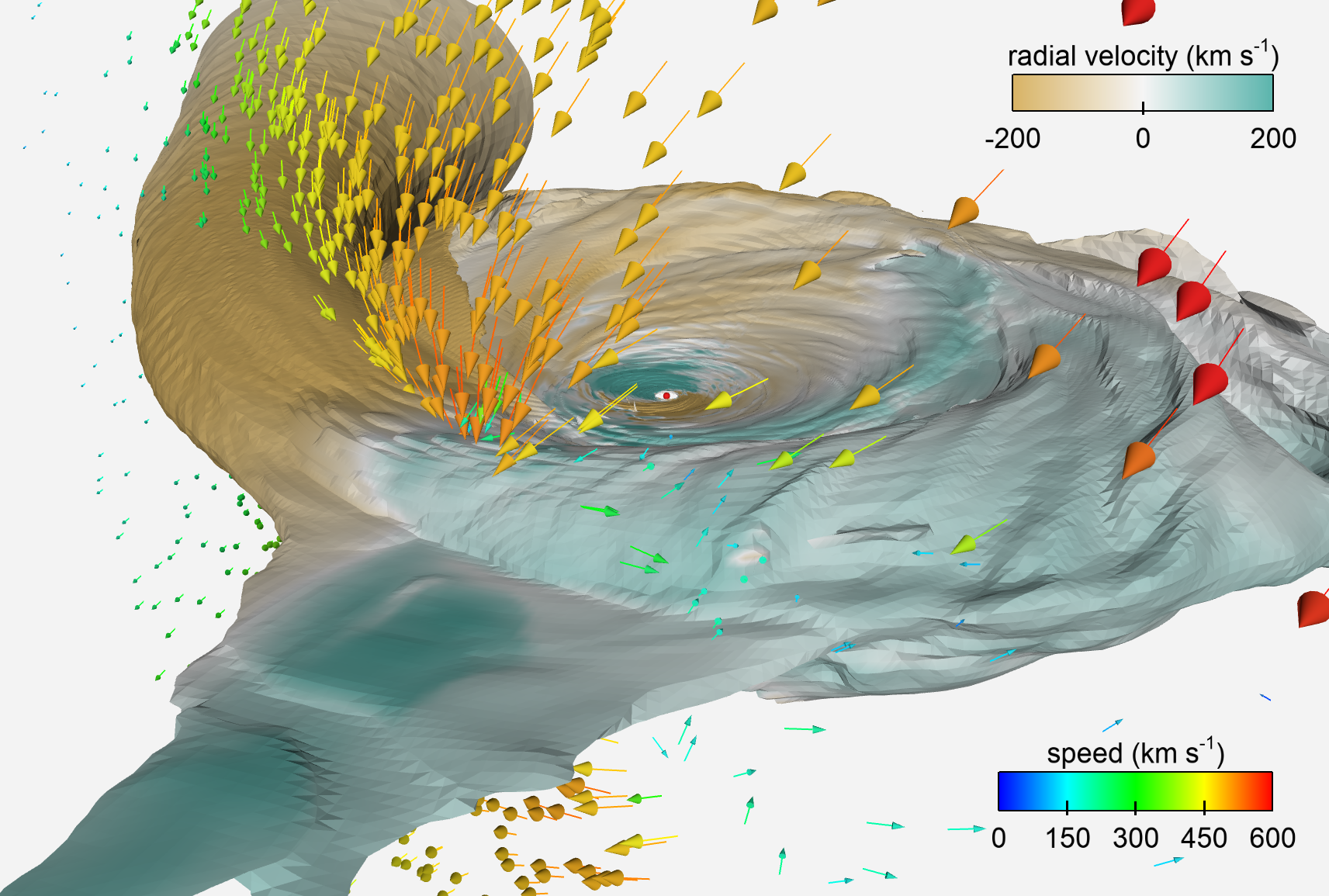}
  \caption{The role of the gravitationally-focused stellar wind in the stream-disk interaction is illustrated by wind velocity vectors in a vertical plane of the RLF model.  The isodensity surface is at $10^{-12}\,{\rm g\, cm^{-3}}$ and colored by the radial velocity away from the neutron star.
  \label{fig:CFstreampinch}}
\end{figure*}

We can use the estimates of $\dot M_{HL}$ given in Table \ref{tab:gradients} to gauge the relevance of wind accretion relative to RLO.
The mass flux through the $L_1$ region is $\sim 7\times 10^{17} \,{\rm g\,s^{-1}}$.  This value is slightly different between
the RLF and RLS models because we use a slightly different density for the photosphere at the Roche surface in order to get a more
stable wind in the RLS model.  This value is comparable to the contribution estimated for wind accretion for the RLS model, 
but more than 
an order of magnitude larger than the contribution from the wind for the RLF model.  
However, not all of this mass flux ends up in the accretion disk because of the stream--disk--wind interaction.
We can estimate the mass flux in the wake moving downstream away from the neutron star.  In both 
cases this is of order half of the mass flux in the tidal stream, although it is difficult to separate the wake coming off
the accretion disk from the surrounding wind.

The relatively low fraction of mass flow through the tidal stream ending up in the accretion disk is a direct result of
the gravitationally focused stellar wind flowing over the disk and impacting the tidal stream.
The result is a shock driven into the tidal stream, decelerating the flow and compressing it into the disk midplane.
The structure of the wind flow driving this stream termination shock is illustrated in Figure \ref{fig:CFstreampinch}.
As a consequence, only about half of the stream mass flux becomes part of the orbiting accretion disk.  
The rest is swept down-wind.

The mass accretion rates given in Table \ref{tab:mf} are time averages of the mass flux through the inner surface of 
the computational grid.  
These values are lower than should be expected in these models
because we do not include viscous transport in our simulations.
As a result, the mass flow through the disk is artificially slow.  
This is a much bigger problem here than in the wind-captured disks because of the large mass flux feeding into the
outer edge of the disk in the RLO models as opposed to wind accretion onto the full face of the disk in the 
wind-captured disk models.  In addition, the larger radial extent of the disks in the \textit{Roche Lobe} models leads to a larger 
drift time through the disk.
The long timescale for accreting though the disk implies the time to fill an equilibrium disk is much larger than our simulation time and we were not able to reach an equilibrium by adding mass as we did for the wind-captured disks.
Based on mass flux at different radii, we estimate that $\sim 3\times 10^{17} {\rm g\, s^{-1}}$ is fed into the outer regions of the disk by the tidal stream.  We expect this to represent the mass accretion rate onto the neutron star in the RLF model, but 
may represent only half of the mass accretion rate in the RLS model due to the accretion from the (very) slow stellar wind in the equatorial plane.

\section{Discussion} \label{sec:discussion}

The simulations presented here represent a first look at the global 3D dynamics of the circumstellar gas in HMXBs, but 
neglect some key physics.  We do not consider any feedback of the accretion-driven x-ray luminosity on the circumstellar gas.
The x-ray flux from the accreting star can photo-ionize the circumstellar gas, changing the momentum coupling between the supergiant's luminosity and the gas and potentially decreasing (or increasing) the radiative acceleration of the wind
\citep{FranssonFabian,bkf1990,2012ApJ...757..162K,SANDER}.

Our treatment of the wind acceleration is kept very simple to enable these large-scale 3D simulations.  
First, we assume that this acceleration is always in the radial direction and the photon flux depends only on radius.  
This is not necessarily the case near the surface of a distorted star.  In particular, tidal and rotational distortion of 
the star implies that near the distorted surface the vector direction of the net radiative flux is non-radial.  This
non-radial nature of $\vec a_{rad}$ may diminish the wind-compressed disk effect that focuses the wind into the equatorial plane \citep{noWCD}.  The flux of photons from the surface of the distorted star will also vary by position on the star due to
von Zeipel's theorem, wherein the $L_1$ region and equator of the supergiant will have a lower effective temperature and photon flux relative to the poles of the supergiant.  \cite{Hirai2021} have shown that this gravity darkening can diminish the focusing 
effect of the binary potential.

Second, we parameterize the wind acceleration by choosing two constants that represent a statistical measure of the absorption lines,
assuming these parameters are constant in space and time.
More detailed modeling of the microphysics shows that this can be a poor assumption \citep{Sander2017}, often leading to
lower terminal wind speeds and more gradual acceleration than predicted by CAK theory.  While we adjusted the parameters in Equation \ref{eqn:cak} to produce our \textit{Slow} wind models, the effective $\beta$ of $\sim 0.70$ produces a much 
more rapid acceleration than found in modern wind acceleration models \citep{SANDER}.
For comparison, our \textit{Slow} wind model has a wind speed of $\sim 460\, {\rm km\, s^{-1}}$ at the orbit of the neutron star while 
\cite{SANDER} finds a wind speed of only $\sim 100\, {\rm km\, s^{-1}}$.

These simulations follow the accreting flow down to a distance of $R_{in}\sim 2\times 10^9$ cm from the neutron star, not all the way to the stellar surface.
This distance scale corresponds roughly to the size of the magnetopause where the accretion flow interacts with the magnetic field of the neutron star \citep{1975A&A....39..185I}.
We find that the flow on this scale  has two very distinct modes.  It is either a thin Keplerian accretion disk or it is fully turbulent and spherically symmetric (averaging over the turbulent motions).  

Because our simulations assume an ideal inviscid gas, there is no mechanism for angular momentum transport in the
accretion disk other than hydrodynamic waves.  Tidally-induced spiral shocks can drive mass accretion, but this process is
ineffective at small radii in the disk.  As such, these models cannot quantitatively address the mass accretion rate at small radii within the disk.
One must include viscous transport to be able to quantify how much of the outer accretion disk reaches the inner regions of the disk and accretes onto the neutron star.  This is particularly relevant to the RLO models and quantifying how much of the wind and tidal stream is accreted versus swept downstream.

In the case of disk accretion, the angular momentum accreted onto the stellar surface will be dictated by the
dynamical interaction of the neutron star magnetic field with the inner region of the Keplerian accretion disk.
Our models address the presence of an accretion disk but not how much of the angular momentum in the disk reaches the accreting neutron star.
In contrast, our models with a turbulent accretion flow have effectively zero angular momentum at $R_{in}$ and presumably zero accreted onto the neutron star.
The presence of large scale ($\gtrsim R_{acc}$) dense clumps in the wind could alter both of these scenarios.  In the case of a wind-captured disk with small mass, a large clump in the wind might be sufficient to annihilate the disk and lead to a period of negligible angular momentum accretion.  In the case of turbulent BHL accretion, an off-center clump might form a transient disk leading to a period of pulsar spin up or spin down.

\section{Conclusion} \label{sec:conclusion}

We present 3D hydrodynamical simulations of the circumstellar gas flow in the HMXB Vela X-1 to investigate the gravitational capture of the supergiant’s wind and subsequent accretion onto the neutron star companion.
By using a coupled  system of spherical grids we capture the complicated dynamics of a slow wind accelerated off the surface of a distorted star and follow the dynamics 
of wind accretion without making any assumptions about the upstream flow.  

We present six models, varying wind speed and Roche lobe filling factor.  We find three distinct modes of accretion: classical wind accretion, RLO, and wind-captured disk accretion.  
For fast winds from a roughly spherical supergiant (minimal tidal distortion), the accretion dynamics are well described by the
classical picture of wind accretion first described by \cite{davidsonostriker}.  In contrast to hydrodynamical simulations of
idealized BHL accretion, however, we find that the flow behind the wind bowshock is turbulent.  This turbulence is generated 
in our simulations by density inhomogeneities in the wind impacting the bowshock,
and should be expected in HMXBs given the clumpy nature of hot star winds \citep{1980ApJ...241..300L,1984ApJ...284..337O}.
As a consequence of this turbulence, the wind bowshocks in our models are larger 
by a factor of $\sim 5$ than those found in 
idealized BHL simulations and the mass accretion rate is reduced by at least a factor of two.  Moreover, the Mach number of the flow decreases with decreasing radius such that the postshock flow reaching the magnetosphere or surface of the neutron star will be subsonic and highly turbulent.

When the supergiant is filling its Roche lobe, the mass transfer is mediated by an accretion disk fed predominantly by a tidal stream through the $L_1$ point. 
We find that the supergiant wind plays an important role in the mass transfer process.
In particular, the stellar wind streaming over the accretion disk is found to pinch the tidal stream into the 
equatorial plane as the stream reaches the disk.  The result is that roughly half of the mass flux in
the tidal stream is swept downstream of the neutron star rather than flowing into the accretion disk.

In the third case, with sufficiently slow winds and without RLO, we find that the upstream transverse gradients in the wind 
are sufficient to form an accretion disk within the wind bowshock, consistent with theoretical expectations 
\citep{2019PASJ} and previous hydrodynamic simulations \citep{HuarteEspinosa,elmellah2019,xustone}.
In contrast to previous simulations, our models include radiative cooling, which allows the gas to collapse into
a thin Keplerian disk, consistent with the original models of \cite{shakurasunyaev}.
This thin wind-captured disk is fed by shocked wind falling onto the face of the accretion disk rather than a mass flux merging into the outer edge of the disk and then gradually sinking inward through the disk.
If the upstream gradient is relatively small, as in our SpS model with $\epsilon\sim 0.11$, the accretion disk is contained within the wind bowshock.  For larger asymmetries in the wind as in our InS model with $\epsilon\sim 0.26$ this wind-captured disk can
be larger than the nominal BHL bowshock, pushing the bowshock out farther into the wind.

\begin{acknowledgments}
This work was supported by U.S. National Science Foundation grant AST-2308141. 
We thank Andrew Igdal and Lilly Ahrens for their contributions to this study
and Daniel Lucio for building and maintaining a computing environment to 
enable this computational work.  We thank the anonymous referee for their 
thorough review that greatly improved the clarity of this paper.
\end{acknowledgments}

\appendix
\section{Euler Equations on the Binary yin-yang Grid}\label{app:euler}

The Euler equations for an ideal, inviscid gas, written in conservation form for mass, momentum, and energy respectively, are:
\begin{equation}
    \frac{\partial\rho}{\partial t} + \nabla\cdot\rho \vec u = 0 
\end{equation}
\begin{equation}
    \frac{\partial\rho\vec u}{\partial t} + \nabla\cdot\rho \vec u\vec u + \nabla P = \vec a_{ext} 
\end{equation}
\begin{equation}
    \frac{\partial\rho E}{\partial t} + \nabla\cdot (\rho E + P)\vec u  = \rho \dot e_i + \rho\vec u\cdot\vec a_{ext} 
\end{equation}
The total energy per unit mass is given by $E = e_i + \frac{1}{2}u^2$ 
where $e_i$ is the internal energy 
and the ideal equation of state is $P = (\gamma-1)\rho e_i$.  The right hand side includes
source terms for energy loss $\dot e_i$ and external acceleration $a_{ext}$.

We include optically-thin radiative energy loss in the form of thermal bremsstrahlung cooling $\dot e_i \propto \rho T^{1/2}$.
The external acceleration of the gas in the co-rotating frame of the binary system is given by
\begin{equation}
    \vec a_{ext} = -\nabla\Phi - 2 \vec\Omega_{orb} \times \vec u + \vec a_{rad}
\end{equation}
where $\Phi$ is the effective potential given by Equation \ref{eqn:Roche}, which includes
the centrifugal acceleration of the rotating reference frame.  The second term on the right hand side is the Coriolis force.
The radiative acceleration $a_{rad}$ 
given by Equation \ref{eqn:cak} is in the radial direction away from the supergiant.

\begin{figure}
    \centering
      \includegraphics[width=0.6\textwidth]{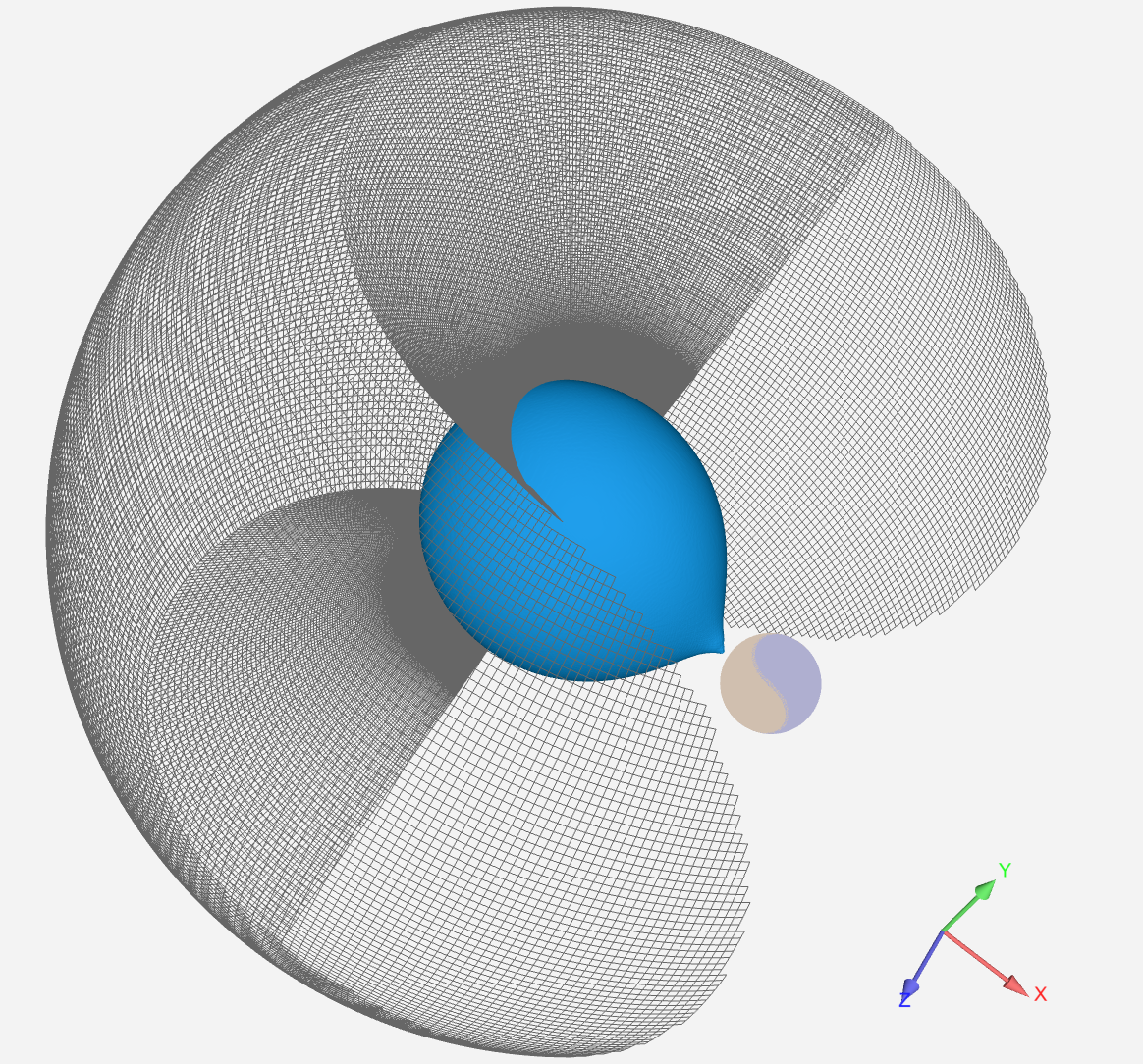}
    \caption{Illustration of the double yin-yang computational grids.  The yin grid of the supergiant grid is removed for clarity.  Both the yin (purple) and yang (brown) grids of the neutron star grid are shown. The blue surface is the surface of the supergiant (here shown for the \textit{Roche Lobe} model), defined entirely on the supergiant grid. The neutron star grid is completely enclosed within the supergiant grid.}
    \label{fig:yinyanggrid}
\end{figure}

These equations are evolved in spherical coordinates using two sets (supergiant and neutron star) of two overset grids in the yin-yang formation \citep{kageyamasato}
as shown in Figure \ref{fig:yinyanggrid}.
The yin grid has a $z$ axis aligned with the rotation vector of the binary system, $\vec\Omega_{orb}$.  The yang grid is 
rotated with respect to the yin grid with the following rotation
\begin{equation}
    x \rightarrow -x \qquad y \rightarrow z \qquad z \rightarrow y.
\end{equation}

For the supergiant grid the first two terms of $\vec a_{ext}$ written out in component form are, for the yin grid
\begin{eqnarray}
    a_r &=& -\frac{GM_{sg}}{r^2} -\frac{GM_{ns}}{r_{ns}^3} \big(r - D\sin\theta\cos\phi\big) + \Omega_{orb}^2 \sin\theta(r\sin\theta - x_{sg}\cos\phi) + 2\Omega_{orb}\, u_\phi\sin\theta  \\
    a_\theta &=& +\frac{GM_{ns}}{r_{ns}^3} D\cos\theta\cos\phi + \Omega_{orb}^2\cos\theta \big(r\sin\theta - x_{sg}\cos\phi\big) + 2\Omega_{orb}\,u_\phi\cos\theta  \\
    a_\phi &=& -\frac{GM_{ns}}{r_{ns}^3} D\sin\theta + \Omega_{orb}^2\,x_{sg}\sin\phi -2 \Omega_{orb}\big(u_r\sin\theta + u_\theta\cos\theta\big)
\end{eqnarray}
and for the yang grid
\begin{eqnarray}
    a_r &=& -\frac{GM_{sg}}{r^2} -\frac{GM_{ns}}{r_{ns}^3}\big(r + D\sin\theta\cos\phi\big) + \Omega_{orb}^2 \big(r(\sin^2\theta\cos^2\phi + \cos^2\phi ) + x_{sg}\sin\theta\cos\phi\big) + 2\Omega_{orb}\, u_\phi\sin\theta  \\
    a_\theta &=& -\frac{GM_{ns}}{r_{ns}^3} D\cos\theta\cos\phi - \Omega_{orb}^2\cos\theta\big(r\sin\theta\sin^2\phi - x_{sg}\cos\phi\big) + 2\Omega_{orb}\big(u_\phi\sin\theta\sin\phi - u_r\cos\phi\big) \\
    a_\phi &=& -\frac{GM_{ns}}{r_{ns}^3} D\sin\theta - \Omega_{orb}^2\sin\phi\big(r\sin\theta\cos\phi + x_{sg}\big) + 2 \Omega_{orb}\sin\phi \big(u_r\cos\theta - u_\theta\sin\theta\big)
\end{eqnarray}
where $x_{sg} = qD/(1+q)$ is the distance from the center of the supergiant to the center of mass of the binary system
and $r_{ns} = (r^2 \mp 2rD\sin\theta\cos\phi + D^2)^{1/2}$ is the distance to the neutron star on the yin (yang) grid.

Similarly, for the neutron star grid, $r$ is $r_{ns}$, 
$r_{sg} = (r^2 \mp 2rD\sin\theta\cos\phi + D^2)^{1/2}$ and $x_{ns} = D/(1+q)$.
For the yin grid
\begin{eqnarray}
    a_r &=& -\frac{GM_{ns}}{r^2} -\frac{GM_{sg}}{r_{sg}^3} \big(r + D\sin\theta\cos\phi\big) + \Omega_{orb}^2 \sin\theta(r\sin\theta + x_{ns}\cos\phi) + 2\Omega_{orb}\, u_\phi\sin\theta  \\
    a_\theta &=& -\frac{GM_{sg}}{r_{sg}^3} D\cos\theta\cos\phi + \Omega_{orb}^2\cos\theta \big(r\sin\theta + x_{ns}\cos\phi\big) + 2\Omega_{orb} \,u_\phi\cos\theta \\
    a_\phi &=& +\frac{GM_{sg}}{r_{sg}^3} D\sin\phi - \Omega_{orb}^2\,x_{ns}\sin\phi -2 \Omega_{orb}\big(u_r\sin\theta + u_\theta\cos\theta\big)
\end{eqnarray}
and for the yang grid
\begin{eqnarray}
    a_r &=& -\frac{GM_{ns}}{r^2} -\frac{GM_{sg}}{r_{sg}^3}\big(r - D\sin\theta\cos\phi\big) + \Omega_{orb}^2 \sin\theta \big(r\sin\theta - x_{ns}\cos\phi\big) + 2\Omega_{orb}\big( u_\theta\cos\phi - u_\phi\cos\theta\sin\phi \big) \\
    a_\theta &=& +\frac{GM_{sg}}{r_{sg}^3} D\cos\theta\cos\phi - \Omega_{orb}^2\cos\theta\big(r\sin\theta\sin^2\phi - x_{ns}\cos\phi\big) + 2\Omega_{orb}\big(u_\phi\sin\theta\sin\phi - u_r\cos\phi\big) \\
    a_\phi &=& -\frac{GM_{sg}}{r_{sg}^3} D\sin\phi + \Omega_{orb}^2\sin\phi\big( r\cos\phi - x_{ns} \big) + 2 \Omega_{orb}\sin\phi \big(u_r\cos\theta - u_\theta\sin\theta\big)
\end{eqnarray}

\newpage


\bibliography{hmxb}{}

\begin{thebibliography}{}
\expandafter\ifx\csname natexlab\endcsname\relax\def\natexlab#1{#1}\fi
\providecommand{\url}[1]{\href{#1}{#1}}
\providecommand{\dodoi}[1]{doi:~\href{http://doi.org/#1}{\nolinkurl{#1}}}
\providecommand{\doeprint}[1]{\href{http://ascl.net/#1}{\nolinkurl{http://ascl.net/#1}}}
\providecommand{\doarXiv}[1]{\href{https://arxiv.org/abs/#1}{\nolinkurl{https://arxiv.org/abs/#1}}}

\bibitem[{{Bielicki} \& {Blondin}(2026)}]{BandB}
{Bielicki}, A., \& {Blondin}, J.~M. 2026, \apj, 1008, 17, \dodoi{10.3847/1538-4357/ae9154}

\bibitem[{{Bjorkman} \& {Cassinelli}(1993)}]{1993ApJ...409..429B}
{Bjorkman}, J.~E., \& {Cassinelli}, J.~P. 1993, \apj, 409, 429, \dodoi{10.1086/172676}

\bibitem[{{Blondin} {et~al.}(1990){Blondin}, {Kallman}, {Fryxell}, \& {Taam}}]{bkf1990}
{Blondin}, J.~M., {Kallman}, T.~R., {Fryxell}, B.~A., \& {Taam}, R.~E. 1990, \apj, 356, 591, \dodoi{10.1086/168865}

\bibitem[{Blondin \& Pope(2009)}]{Blondin_2009}
Blondin, J.~M., \& Pope, T.~C. 2009, The Astrophysical Journal, 700, 95, \dodoi{10.1088/0004-637x/700/1/95}

\bibitem[{{Blondin} \& {Raymer}(2012)}]{blondinraymer}
{Blondin}, J.~M., \& {Raymer}, E. 2012, \apj, 752, 30, \dodoi{10.1088/0004-637X/752/1/30}

\bibitem[{{Blondin} {et~al.}(1991){Blondin}, {Stevens}, \& {Kallman}}]{bsk1991}
{Blondin}, J.~M., {Stevens}, I.~R., \& {Kallman}, T.~R. 1991, \apj, 371, 684, \dodoi{10.1086/169934}

\bibitem[{{Bondi} \& {Hoyle}(1944)}]{BH1944}
{Bondi}, H., \& {Hoyle}, F. 1944, \mnras, 104, 273, \dodoi{10.1093/mnras/104.5.273}

\bibitem[{{Castor} {et~al.}(1975){Castor}, {Abbott}, \& {Klein}}]{cak}
{Castor}, J.~I., {Abbott}, D.~C., \& {Klein}, R.~I. 1975, \apj, 195, 157, \dodoi{10.1086/153315}

\bibitem[{{Colella} \& {Woodward}(1984)}]{colellawoodward}
{Colella}, P., \& {Woodward}, P.~R. 1984, Journal of Computational Physics, 54, 174, \dodoi{10.1016/0021-9991(84)90143-8}

\bibitem[{Davidovits {et~al.}(2022)Davidovits, Federrath, Teyssier, Raman, Collins, \& Nagel}]{PhysRevE.105.065206}
Davidovits, S., Federrath, C., Teyssier, R., {et~al.} 2022, Phys. Rev. E, 105, 065206, \dodoi{10.1103/PhysRevE.105.065206}

\bibitem[{{Davidson} \& {Ostriker}(1973)}]{davidsonostriker}
{Davidson}, K., \& {Ostriker}, J.~P. 1973, The Astrophysical Journal, 179, 585, \dodoi{10.1086/151897}

\bibitem[{{Davies} \& {Pringle}(1980)}]{DaviesPringle}
{Davies}, R.~E., \& {Pringle}, J.~E. 1980, \mnras, 191, 599, \dodoi{10.1093/mnras/191.3.599}

\bibitem[{{Dupree} {et~al.}(1980){Dupree}, {Gursky}, {Black}, {Davis}, {Hartmann}, {Matilsky}, {Raymond}, {Hammerschlag-Hensberge}, {van den Heuvel}, {Burger}, {Lamers}, {Vanden Bout}, {Morton}, {De Loore}, {van Dessel}, {Menzies}, {Whitelock}, {Watson}, {Sanford}, \& {Pollard}}]{1980ApJ...238..969D}
{Dupree}, A.~K., {Gursky}, H., {Black}, J.~H., {et~al.} 1980, \apj, 238, 969, \dodoi{10.1086/158062}

\bibitem[{{Edgar}(2004)}]{Edgar2004}
{Edgar}, R. 2004, \nar, 48, 843, \dodoi{10.1016/j.newar.2004.06.001}

\bibitem[{{El Mellah} {et~al.}(2019{\natexlab{a}}){El Mellah}, {Sander}, {Sundqvist}, \& {Keppens}}]{elmellah2019}
{El Mellah}, I., {Sander}, A.~A.~C., {Sundqvist}, J.~O., \& {Keppens}, R. 2019{\natexlab{a}}, \aap, 622, A189, \dodoi{10.1051/0004-6361/201834498}

\bibitem[{{El Mellah} {et~al.}(2018){El Mellah}, {Sundqvist}, \& {Keppens}}]{elmellah2018}
{El Mellah}, I., {Sundqvist}, J.~O., \& {Keppens}, R. 2018, \mnras, 475, 3240, \dodoi{10.1093/mnras/stx3211}

\bibitem[{{El Mellah} {et~al.}(2019{\natexlab{b}}){El Mellah}, {Sundqvist}, \& {Keppens}}]{windrlof}
---. 2019{\natexlab{b}}, \aap, 622, L3, \dodoi{10.1051/0004-6361/201834543}

\bibitem[{{Fransson} \& {Fabian}(1980)}]{FranssonFabian}
{Fransson}, C., \& {Fabian}, A.~C. 1980, \aap, 87, 102

\bibitem[{{Friend} \& {Abbott}(1986)}]{FriendAbbott}
{Friend}, D.~B., \& {Abbott}, D.~C. 1986, \apj, 311, 701, \dodoi{10.1086/164809}

\bibitem[{{Friend} \& {Castor}(1982)}]{FriendCastor}
{Friend}, D.~B., \& {Castor}, J.~I. 1982, \apj, 261, 293, \dodoi{10.1086/160340}

\bibitem[{Gim{\'{e}}nez-Garc{\'{\i}}a {et~al.}(2016)Gim{\'{e}}nez-Garc{\'{\i}}a, Shenar, Torrej{\'{o}}n, Oskinova, Mart{\'{\i}}nez-N{\'{u}}{\~{n}}ez, Hamann, Rodes-Roca, Gonz{\'{a}}lez-Gal{\'{a}}n, Alonso-Santiago, Gonz{\'{a}}lez-Fern{\'{a}}ndez, Bernabeu, \& Sander}]{Gim_nez_Garc_a_2016}
Gim{\'{e}}nez-Garc{\'{\i}}a, A., Shenar, T., Torrej{\'{o}}n, J.~M., {et~al.} 2016, \aap, 591, A26, \dodoi{10.1051/0004-6361/201527551}

\bibitem[{{Hirai} \& {Mandel}(2021)}]{Hirai2021}
{Hirai}, R., \& {Mandel}, I. 2021, \pasa, 38, e056, \dodoi{10.1017/pasa.2021.53}

\bibitem[{{Hoyle} \& {Lyttleton}(1939)}]{HL1939}
{Hoyle}, F., \& {Lyttleton}, R.~A. 1939, Proceedings of the Cambridge Philosophical Society, 35, 405, \dodoi{10.1017/S0305004100021150}

\bibitem[{{Huarte-Espinosa} {et~al.}(2013){Huarte-Espinosa}, {Carroll-Nellenback}, {Nordhaus}, {Frank}, \& {Blackman}}]{HuarteEspinosa}
{Huarte-Espinosa}, M., {Carroll-Nellenback}, J., {Nordhaus}, J., {Frank}, A., \& {Blackman}, E.~G. 2013, \mnras, 433, 295, \dodoi{10.1093/mnras/stt725}

\bibitem[{{Hunt}(1971)}]{Hunt1971}
{Hunt}, R. 1971, \mnras, 154, 141, \dodoi{10.1093/mnras/154.2.141}

\bibitem[{{Illarionov} \& {Sunyaev}(1975)}]{1975A&A....39..185I}
{Illarionov}, A.~F., \& {Sunyaev}, R.~A. 1975, \aap, 39, 185

\bibitem[{{Kageyama} \& {Sato}(2004)}]{kageyamasato}
{Kageyama}, A., \& {Sato}, T. 2004, Geochemistry, Geophysics, Geosystems, 5, Q09005, \dodoi{10.1029/2004GC000734}

\bibitem[{{Karino} {et~al.}(2019){Karino}, {Nakamura}, \& {Taani}}]{2019PASJ}
{Karino}, S., {Nakamura}, K., \& {Taani}, A. 2019, \pasj, 71, 58, \dodoi{10.1093/pasj/psz034}

\bibitem[{{Kretschmar} {et~al.}(2021){Kretschmar}, {El Mellah}, {Mart{\'\i}nez-N{\'u}{\~n}ez}, {F{\"u}rst}, {Grinberg}, {Sander}, {van den Eijnden}, {Degenaar}, {Ma{\'\i}z Apell{\'a}niz}, {Jim{\'e}nez Esteban}, {Ramos-Lerate}, \& {Utrilla}}]{kretschmar2021}
{Kretschmar}, P., {El Mellah}, I., {Mart{\'\i}nez-N{\'u}{\~n}ez}, S., {et~al.} 2021, \aap, 652, A95, \dodoi{10.1051/0004-6361/202040272}

\bibitem[{{Krti{\v{c}}ka} {et~al.}(2012){Krti{\v{c}}ka}, {Kub{\'a}t}, \& {Skalick{\'y}}}]{2012ApJ...757..162K}
{Krti{\v{c}}ka}, J., {Kub{\'a}t}, J., \& {Skalick{\'y}}, J. 2012, \apj, 757, 162, \dodoi{10.1088/0004-637X/757/2/162}

\bibitem[{Leahy \& Leahy(2015)}]{https://prism.ucalgary.ca/handle/1880/50423}
Leahy, D.~A., \& Leahy, J.~C. 2015, A calculator for Roche lobe properties,  PRISM, \dodoi{10.11575/PRISM/10182}

\bibitem[{{L{\'e}pine} \& {Moffat}(2008)}]{2008AJ....136..548L}
{L{\'e}pine}, S., \& {Moffat}, A. F.~J. 2008, \aj, 136, 548, \dodoi{10.1088/0004-6256/136/2/548}

\bibitem[{{Lubow} \& {Shu}(1975)}]{LubowShu}
{Lubow}, S.~H., \& {Shu}, F.~H. 1975, \apj, 198, 383, \dodoi{10.1086/153614}

\bibitem[{{Lucy} \& {White}(1980)}]{1980ApJ...241..300L}
{Lucy}, L.~B., \& {White}, R.~L. 1980, \apj, 241, 300, \dodoi{10.1086/158342}

\bibitem[{{Manousakis} {et~al.}(2012){Manousakis}, {Walter}, \& {Blondin}}]{manousakis2012}
{Manousakis}, A., {Walter}, R., \& {Blondin}, J.~M. 2012, \aap, 547, A20, \dodoi{10.1051/0004-6361/201219717}

\bibitem[{{McCray} {et~al.}(1984){McCray}, {Kallman}, {Castor}, \& {Olson}}]{1984ApJ...282..245M}
{McCray}, R., {Kallman}, T.~R., {Castor}, J.~I., \& {Olson}, G.~L. 1984, \apj, 282, 245, \dodoi{10.1086/162197}

\bibitem[{{Mochnacki}(1984)}]{1984ApJS...55..551M}
{Mochnacki}, S.~W. 1984, \apjs, 55, 551, \dodoi{10.1086/190967}

\bibitem[{{Owocki} {et~al.}(1994){Owocki}, {Cranmer}, \& {Blondin}}]{OCB1994}
{Owocki}, S.~P., {Cranmer}, S.~R., \& {Blondin}, J.~M. 1994, \apj, 424, 887, \dodoi{10.1086/173938}

\bibitem[{{Owocki} {et~al.}(1996){Owocki}, {Cranmer}, \& {Gayley}}]{noWCD}
{Owocki}, S.~P., {Cranmer}, S.~R., \& {Gayley}, K.~G. 1996, \apjl, 472, L115, \dodoi{10.1086/310372}

\bibitem[{{Owocki} \& {Rybicki}(1984)}]{1984ApJ...284..337O}
{Owocki}, S.~P., \& {Rybicki}, G.~B. 1984, \apj, 284, 337, \dodoi{10.1086/162412}

\bibitem[{{Ruffert}(1999)}]{Ruffert1999}
{Ruffert}, M. 1999, \aap, 346, 861, \dodoi{10.48550/arXiv.astro-ph/9903304}

\bibitem[{{Sander} {et~al.}(2018){Sander}, {Fürst}, {Kretschmar}, {Oskinove}, {Todt}, {Hainich}, {Shenar}, \& {Hamann}}]{SANDER}
{Sander}, A. A.~C., {Fürst}, F., {Kretschmar}, P., {et~al.} 2018, \aap, 610, A60, \dodoi{10.1051/0004-6361/201731575}

\bibitem[{{Sander} {et~al.}(2017){Sander}, {Hamann}, {Todt}, {Hainich}, \& {Shenar}}]{Sander2017}
{Sander}, A.~A.~C., {Hamann}, W.-R., {Todt}, H., {Hainich}, R., \& {Shenar}, T. 2017, \aap, 603, A86, \dodoi{10.1051/0004-6361/201730642}

\bibitem[{{Savonije}(1983)}]{Savonije1983}
{Savonije}, J. 1983, in Accretion-Driven Stellar X-ray Sources, ed. W.~H.~G. {Lewin} \& E.~P.~J. {van den Heuvel}, 343--366

\bibitem[{{Shakura} \& {Sunyaev}(1973)}]{shakurasunyaev}
{Shakura}, N.~I., \& {Sunyaev}, R.~A. 1973, \aap, 500, 33

\bibitem[{{Shapiro} \& {Lightman}(1976)}]{ShapiroLightman}
{Shapiro}, S.~L., \& {Lightman}, A.~P. 1976, \apj, 204, 555, \dodoi{10.1086/154203}

\bibitem[{{Tauris} \& {van den Heuvel}(2023)}]{2023.book}
{Tauris}, T.~M., \& {van den Heuvel}, E. P.~J. 2023, {Physics of Binary Star Evolution. From Stars to X-ray Binaries and Gravitational Wave Sources}, \dodoi{10.48550/arXiv.2305.09388}

\bibitem[{{Xu} \& {Stone}(2019)}]{xustone}
{Xu}, W., \& {Stone}, J.~M. 2019, \mnras, 488, 5162, \dodoi{10.1093/mnras/stz2002}

\end{thebibliography}
\bibliographystyle{aasjournal}



\end{document}